\documentclass[twocolumn]{aastex702}
\pdfoutput=1
\usepackage{amsmath}
\usepackage{graphicx}
\newcommand{\Msun}{M_\odot}
\newcommand{\kms}{\mathrm{km\,s^{-1}}}
\newcommand{\NXBA}{0.94}
\newcommand{\CdofA}{$C=2648.6$ for 2133 degrees of freedom}
\newcommand{\NfgA}{$16.0\pm2.0$}
\newcommand{\sigNA}{$1.06^{+0.04}_{-0.06}$}
\newcommand{\TmA}{$8.6\pm0.9$}
\newcommand{\sigTA}{$0.40$ ($>0.29$)}
\newcommand{\FeA}{$1.49^{+0.11}_{-0.12}$}
\newcommand{\ABkTA}{$2.0^{+0.5}_{-0.3}$}
\newcommand{\ABA}{10\%}
\newcommand{\ABrange}{0--40\%}
\newcommand{\LtenA}{$8.8\pm0.8$}
\newcommand{\LfiveA}{$3.0\pm0.2$}
\newcommand{\Llocal}{$\approx3$}
\newcommand{\NtwoXXV}{$+108\,(+28,+199)$}
\newcommand{\XXVIgc}{$+141\pm51$}
\newcommand{\XXVIpair}{$+142\pm47$}
\newcommand{\XXVIall}{$+133\pm38$}
\newcommand{\XXVpair}{$+46\pm44$}
\newcommand{\FeIpair}{$+18\pm29$}

\shorttitle{Unresolved stellar X-rays of the Galactic nucleus with XRISM}
\shortauthors{Wang et al.}

\begin{document}

\title{XRISM and Chandra X-ray spectroscopy of the unresolved stellar emission in the Galactic nucleus}

\author[0000-0002-9279-4041]{Q. Daniel Wang}
\affiliation{Department of Astronomy, University of Massachusetts Amherst, Amherst, MA 01003, USA}
\email[show]{wqd@umass.edu}

\author[0000-0003-1130-5363]{Masayoshi Nobukawa}
\affiliation{Nara University of Education, Takabatake-cho, Nara 630-8528, Japan}
\email{}

\author[0000-0002-9709-5389]{Hideki Uchiyama}
\affiliation{Faculty of Education, Shizuoka University, 836 Ohya, Suruga-ku, Shizuoka 422-8529, Japan}
\email{}

\author{Shuinai Zhang}
\affiliation{Purple Mountain Observatory, Chinese Academy of Sciences, Nanjing 210023, China}
\email{}

\begin{abstract}
The hard X-ray emission of the Galactic nucleus is attributed largely to unresolved cataclysmic variables (CVs) and active binaries (ABs), yet its emissivity per unit stellar mass rises toward Sgr~A*. We combine XRISM Resolve spectra of three nuclear-disk fields with 1.46\,Ms of Chandra data and a Galactic mass model. In GC\_3, $9.6'$ (23\,pc projected) west of Sgr~A*, CVs and ABs account for the unresolved emission above 3\,keV, with $L_{5-8}/M_*\approx$ \LfiveA\,$\times10^{27}\,\mathrm{erg\,s^{-1}}\,\Msun^{-1}$. At $4'$--$5'$ (10--13\,pc), this spectrum scaled by mass plus a 1\,keV plasma suffices; stellar Fe line fluxes per unit mass match GC\_3 within 15--30\%, and the Fe\,XXV excess is diffuse. The plasma, near ionization equilibrium, suggests a central-cluster outflow. The GC\_3 calibration accounts for $>$90\% of the Chandra 6--9\,keV emission west of Sgr~A*; the excess lies east, near recent star formation. Relative to the stars, Fe\,XXVI is redshifted by $142\pm47\,(\mathrm{stat})\pm27\,(\mathrm{sys})\,\kms$ (2.6$\sigma$), more than Fe\,XXV and Fe\,I K$\alpha$ ($46\pm44$ and $18\pm29\,\kms$). If Fe\,I K$\alpha$ arises at white-dwarf (WD) surfaces, the mean WD mass is $\lesssim1\,\Msun$ ($2\sigma$) and the larger Fe\,XXVI shift is consistent with settling flows in magnetic CVs. The Fe abundance of 1.5 solar strengthens the lines, and the line ratios disfavor dominant intermediate polars; the continuum emissivity, three times the local value, requires more accreting WDs per unit mass or higher accretion rates. Line-resolved spectroscopy separates stellar from diffuse emission and probes WD masses kinematically.
\end{abstract}

\keywords{Galactic center (565) --- Cataclysmic variable stars (203) --- White dwarf stars (1799) --- X-ray astronomy (1810) --- High resolution spectroscopy (2096)}

\section{Introduction}\label{sec:intro}

The Galactic ridge, bulge, and center all show hard X-ray emission that looks diffuse at the angular resolution of most telescopes. Its intensity follows the stellar mass \citep{Revnivtsev2006}, deep Chandra observations resolve much of it into faint point sources, spatially and/or spectrally \citep{Wang2002,Muno2004,Revnivtsev2009}, and its emissivity per unit stellar mass is similar to that of the X-ray sources near the Sun, mostly cataclysmic variables (CVs) and coronally active binaries (ABs) \citep{Sazonov2006}. The spectrum shows strong Fe\,K lines at 6.4, 6.7, and 6.97\,keV \citep{Koyama2007,Uchiyama2011,Yuasa2012}.

The inner Galaxy ($\lesssim0.5^\circ$ from Sgr~A*) differs in one respect: its X-ray emissivity per unit stellar mass appears to increase toward Sgr~A*. In XMM-Newton images the 2--10\,keV emissivity rises from $\approx5\times10^{27}\,\mathrm{erg\,s^{-1}}\,\Msun^{-1}$ at $20'$ to nearly twice that value at $2'$ \citep{Heard2013}, and Chandra resolves at least 40\% of the 4--8\,keV emission at $2'$--$4'$ from Sgr~A* into point sources brighter than $10^{31}\,\mathrm{erg\,s^{-1}}$ \citep{Revnivtsev2007}.
The density of X-ray point sources also rises toward the center faster than the stellar density \citep{Hong2009}, and hard sources, probably intermediate polars, are concentrated toward Sgr~A* \citep{Mandel2026}. In 4--12\,keV, SRG/ART-XC finds an average emissivity of the nuclear disk about three times the ridge value, peaking at its center \citep{Nezabudkin2026}. The Fe\,XXV line shows the clearest excess: relative to the stellar mass, it is at least twice as strong at $|l|=0.1^\circ$ as farther out \citep{Uchiyama2011,Nishiyama2013,Yasui2015} and 1.3--1.5 times stronger within $|l|<1^\circ$ than in the bulge \citep{Anastasopoulou2023}. These excesses have been attributed to truly diffuse hot ($\sim$7\,keV) plasma \citep{Nishiyama2013,Yasui2015}, to stellar populations with higher Fe abundances \citep{Anastasopoulou2023}, to more magnetic CVs with massive white dwarfs (WDs) \citep{Hailey2016,Mandel2026}, or to errors in the mass models \citep{Heard2013,Nezabudkin2026}. At CCD resolution these options are difficult to separate, because each changes the 6--7\,keV spectrum in similar ways.

The nuclear stellar disk and the nuclear star cluster around Sgr~A* are the densest stellar systems in the Galaxy. Most of their stars formed more than 8\,Gyr ago, with a recent burst in the disk \citep{Nogueras-Lara2020,Schultheis2021}. Chandra has detected thousands of X-ray sources there, probably mostly magnetic CVs \citep{Muno2009,Zhu2018}, and NuSTAR found a hard, centrally concentrated component attributed to intermediate polars with massive WDs \citep{Perez2015,Hailey2016,Hong2016}. The Fe line ratios of the resolved sources near Sgr~A* also suggest massive WDs if they are non-magnetic CVs \citep{Xu2019}. Such estimates rest on continuum temperatures and line ratios at CCD resolution and depend on the assumed mix of CV classes and accretion geometry \citep{Mukai2017,Shaw2020}.

The Resolve microcalorimeter on XRISM \citep{Tashiro2025} changes this. It separates the Fe\,XXV He$\alpha$ complex into its resonance ($w$), intercombination ($x$, $y$), and forbidden ($z$) lines, resolves Fe\,XXVI Ly$\alpha_1$ and Ly$\alpha_2$, and measures line centroids to a few tens of $\kms$. The lines of accreting WDs carry the gravitational redshift of the WD surface and the velocity of the gas that settles onto it, and Resolve has already measured the orbital motion of a WD from its Fe\,K lines \citep{Ohshiro2026}. Truly diffuse gas, by contrast, should share the rotation of the interstellar medium and have narrower lines. Line-resolved spectra can therefore tell stellar and diffuse emission apart, provided the velocity of the stars themselves is known.

In this paper we analyze the Resolve spectra of three fields of the nuclear stellar disk, together with Chandra data, to (1) calibrate the spectrum of the unresolved stellar emission per unit stellar mass in a field free of bright diffuse structures and ask what raises its emissivity above the local value, (2) separate the stellar and diffuse contributions in fields closer to Sgr~A* and, with Chandra, compare them across the inner $\sim0.5^\circ$ ($\sim$70\,pc), and (3) measure the Fe line velocities relative to the stars. Section~\ref{sec:data} describes the data and Section~\ref{sec:ana} the analysis; the results follow in Section~\ref{sec:res}, the discussion in Section~\ref{sec:disc}, and a summary in Section~\ref{sec:sum}. We adopt a distance of 8.18\,kpc to the Galactic center \citep{GRAVITYCollaboration2019}, so that $1'$ corresponds to 2.4\,pc. Distances from Sgr~A* are projected distances throughout.

\section{Observations and data reduction}\label{sec:data}

\begin{figure*}
\centering
\includegraphics[width=\textwidth]{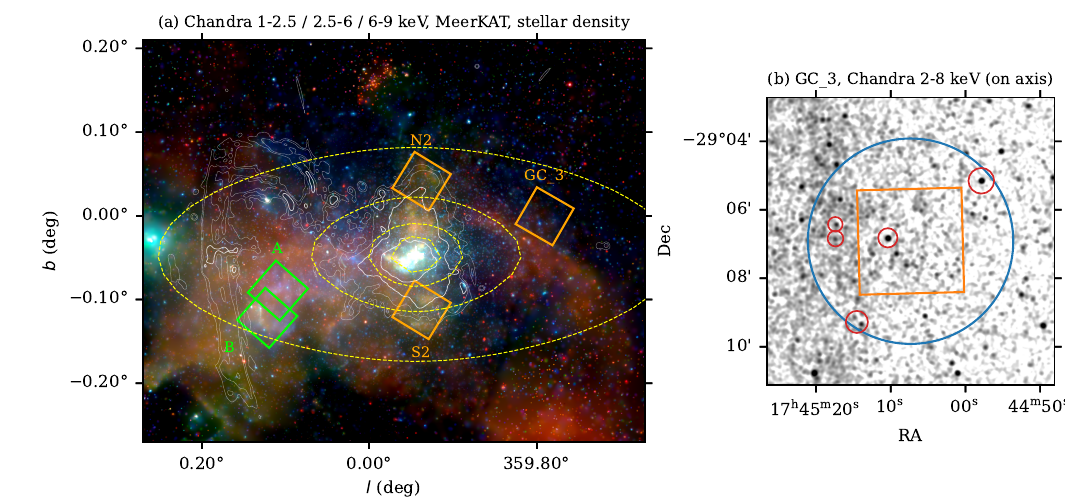}
\caption{(a) Chandra ACIS-I image of the inner Galactic center in Galactic coordinates (adaptively smoothed; red 1--2.5\,keV, green 2.5--6\,keV, blue 6--9\,keV; \citealt{Wang2022}), with MeerKAT 1.28\,GHz contours at 3, 5, 10, and 40\,mJy\,beam$^{-1}$ (white; the faint levels trace the Arches filaments; \citealt{Heywood2022}), contours of the stellar surface density of the \citet{Hunter2024} model (yellow dashed; $\log\Sigma_*=4.75$, 5.0, 5.25, and 5.5 in $\Msun\,\mathrm{pc^{-2}}$), the Resolve arrays of the fields used here (orange), and those of the superbubble fields (green).
(b) Chandra 2--8\,keV intensity around GC\_3 from the two on-axis observations (ObsIDs 7035 and 2293; smoothed, logarithmic scale), with the $3'$ circle used for the spectra (blue), the Resolve array (orange), and the sources excluded from the unresolved Chandra spectrum (red).
\label{fig:layout}}
\end{figure*}

\subsection{XRISM Resolve}\label{sec:data:resolve}

We use three Resolve pointings in the nuclear stellar disk (Table~\ref{tab:obs}; Figure~\ref{fig:layout}). GC\_3 lies in the disk plane at $(l,b)=(359.79^\circ,0.00^\circ)$, $9.6'$ west of Sgr~A*, a projected distance of 23\,pc. The XRISM team chose it to avoid bright diffuse structures, and above 5\,keV its spectrum is dominated by unresolved stellar emission. Sgr~A~N2 and S2 lie $5.3'$ north and $4.0'$ south of Sgr~A* (13 and 10\,pc in projection), close to the minor axis of the disk. They contain soft diffuse emission in addition to the stars, possibly from an outflow from the central region. For comparison we also use a Resolve field toward the superbubble around the Quintuplet cluster, $(l,b)=(0.11^\circ,-0.09^\circ)$, which contains diffuse hot gas (ObsIDs 300045010 and 300045020; 121\,ks in total after screening).

\begin{deluxetable*}{lcccccc}
\tablecaption{Observations\label{tab:obs}}
\tablehead{\colhead{Field} & \colhead{Instrument} & \colhead{ObsID} & \colhead{Date} & \colhead{$(l,b)$ (deg)} & \colhead{Exposure (ks)} & \colhead{$\Sigma_*$ ($10^4\,\Msun\,\mathrm{pc^{-2}}$)}}
\startdata
GC\_3 & Resolve & 300046010 & 2024-08-28 & 359.790, $-$0.001 & 125.8 / 102.8 & 7.8 \\
Sgr A N2 & Resolve & 201029010 & 2025-08-24 & 359.938, +0.041 & 58.6 / 51.4 & 8.5 \\
Sgr A S2 & Resolve & 201028010 & 2025-08-22 & 359.938, $-$0.112 & 60.5 / 49.2 & 11.8 \\
GC\_3 & ACIS-I & 7035, 2293 & 2006, 2001 & on axis & 38, 11 & \nodata \\
GC\_3 & ACIS-I & 35 ObsIDs & 2000--2020 & off axis & 1457 & \nodata \\
\enddata
\tablecomments{Resolve exposures are before and after screening. $\Sigma_*$ is the mean stellar surface density within $3'$ in the \citet{Hunter2024} model.}
\end{deluxetable*}

All observations were made with the gate valve closed, which limits the useful band to $\gtrsim2$\,keV. We started from the cleaned event files of the standard pipeline (software Hea\_21Aug2024\_V6.34 with CALDB 20240815 for GC\_3; Hea\_12Mar2025\_V6.35 with CALDB 20241115 for N2 and S2). With \texttt{ftcopy} we kept high-resolution primary events (\texttt{ITYPE}\,=\,0) above 0.3\,keV that pass the rise-time cut recommended by the XRISM team, $46<\mathtt{RISE\_TIME}+0.00075\,\mathtt{DERIV\_MAX}<58$, and are not flagged in \texttt{STATUS[4]}; the calibration pixel (12) and pixel 27 were excluded. Intervals with a cut-off rigidity below 6\,GV were removed with \texttt{maketime} and \texttt{extractor}. The remaining exposures are 102.8, 51.4, and 49.2\,ks for GC\_3, N2, and S2.

Event energies were corrected to the solar-system barycenter by rescaling the pulse-invariant channels with the mean barycentric velocity of each observation, and velocities are quoted in the local standard of rest (LSR), which for the standard solar motion adds $10.3\,\kms$ in these directions. Spectra were extracted with \texttt{xselect} and binned with the optimal scheme of \citet{Kaastra2016} (\texttt{ftgrouppha}, \texttt{grouptype=opt}). This scheme sets the bin width at each energy from the instrumental resolution and the number of counts per resolution element, so that the bins are as wide as they can be without loss of spectral information; it imposes no minimum number of counts per bin. For GC\_3 it gives about 1700 bins between 2 and 10\,keV.
The non-X-ray background (NXB) was generated with \texttt{rslnxbgen} from the night-Earth database, for the same pixels and rigidity cut, and is only 4.3\% of the 6.5--7.1\,keV count rate of GC\_3. Response matrices were made with \texttt{rslmkrmf} (size option S for the line fits) and exposure maps with \texttt{xaexpmap}.

\subsubsection{Stray light from two bright sources}\label{sec:data:stray}

Two bright point sources near Sgr~A* scatter light into N2 and S2: the low-mass X-ray binary AX~J1745.6$-$2901, which is bright in the Xtend images of all three observations, and the transient MAXI~J1744$-$294 ($18''$ from Sgr~A*), which went into outburst in early 2025 \citep{Parra2026} and is still bright in the Xtend images of 2025 August.
We traced each source through the mirror with \texttt{xaarfgen}. The fraction of its photons that falls on the Resolve array is 0.74\% (MAXI~J1744$-$294) and 0.28\% (AX~J1745.6$-$2901) in S2, 0.11\% and 0.12\% in N2, and below $2\times10^{-5}$ for AX~J1745.6$-$2901 in GC\_3, $8'$ away. The spectra of both sources were measured with the simultaneous Xtend data, extracted with \texttt{extractor} from annuli of $15''$--$40''$ that avoid the piled-up cores, with responses from \texttt{xtdrmf} and \texttt{xaarfgen}. The two sources are $83''$ apart, so each annulus contains light from both (7\% and 15\% of the other source, against 27\% and 32\% of its own); we fitted the two spectra jointly with the four corresponding ARFs, using an absorbed disk blackbody plus power law with Fe\,K emission and absorption lines for each source. Folded through the stray-light ARFs, they contribute 23\% of the net Resolve counts of S2 at 5--6.4\,keV and 14\% at 6.5--7.1\,keV (9\% and 4\% in N2), almost all of it continuum. We add this predicted contribution to the background of N2 and S2. GC\_3 is not affected.

\subsubsection{Effective area for extended emission}\label{sec:data:arf}

The effective area for diffuse emission needs care, because the $1.3'$ half-power diameter of the Resolve mirror scatters photons into and out of the $3'\times3'$ array.
An ancillary response file (ARF) for extended emission is the effective area with which photons from an assumed source region are detected on the array, so it depends on that region. We computed ARFs with the ray-tracing tool \texttt{xaarfgen} for uniform emission filling a circle of radius $3'$ around each pointing and, for GC\_3, also circles of $6'$ and $9'$, all expressed per unit flux of the $3'$ circle. The $3'$ ARF assumes that nothing is emitted outside the circle. It omits the photons that emission beyond $3'$ scatters onto the array, so fluxes derived with it are too high. For uniform emission the $9'$ ARF exceeds it by 3.5\% at 2--3\,keV and by 7.2\% at the Fe\,K lines (the same for all of them to within 0.5\%), an energy dependence that follows that of the point-spread function; the $6'$ ARF is within 1\% of the $9'$ one.

The broadband fit of GC\_3, which sets the absolute emissivity, uses the $9'$ ARF. All other fits use the $3'$ ARF, so that the three fields are treated alike: the Fe\,K line fits (Section~\ref{sec:ana:lines}) and the broadband fits of N2 and S2 (Section~\ref{sec:ana:diffuse}). We correct their results to first order. The line fluxes of Table~\ref{tab:lines} and the recombination-edge limits are divided by 1.07; line ratios, equivalent widths, and centroids need no correction.

The real emission is not uniform, and near Sgr~A* it is brighter outside the fields than inside. We measured the effect with ARFs computed for images of the sky within $6'$ of each pointing (\texttt{xaarfgen} in image mode), again per unit flux of the $3'$ circle. The images are the stellar surface density of the mass model (Section~\ref{sec:data:stars}) and the Chandra intensity at 2.5--6 and 6--9\,keV (Figure~\ref{fig:layout}a), with AX~J1745.6$-$2901 masked. For emission that follows the stars, the ratio to the $3'$ ARF at the Fe\,K lines is 1.12 (GC\_3), 1.08 (N2), and 1.09 (S2), within 4\% of the factor applied; the stellar line fluxes and the emissivity of GC\_3 carry this uncertainty. For emission that follows the 2.5--6\,keV Chandra image, the ratio at 2--5\,keV is 1.02--1.06 in GC\_3, 1.10--1.13 in N2, and 1.25--1.29 in S2, which receives light scattered from the bright region around Sgr~A*, $4'$ away. The emission measures and luminosities of the diffuse plasma (Table~\ref{tab:diffuse}) are therefore divided by 1.12 (N2) and 1.27 (S2). At 6--9\,keV the Chandra-weighted ratio of S2 is 1.20, against 1.09 for the stars, so about 10\% of the Fe\,K band counts of S2 may be scattered light that does not come from the stars in the field.

\subsection{Chandra ACIS}\label{sec:data:chandra}

Chandra provides the normalization and the soft part of the spectrum of the unresolved emission, and the positions of the point sources that must be excluded. Within $4'$ of GC\_3 only two ACIS-I observations are on axis: ObsIDs 7035 (2006, 38\,ks) and 2293 (2001, 11\,ks). Sources were detected in their merged 2--8\,keV image (\texttt{merge\_obs}) with \texttt{wavdetect}. We quote the flux of a source as its 2--8\,keV net counts divided by the exposure map at its position, which \texttt{merge\_obs} computes for a photon energy of 4\,keV. This quantity, in photons\,cm$^{-2}$\,s$^{-1}$, is the flux of 4\,keV photons that would give the observed counts; it accounts for the variation of the effective area and exposure across the field but not for the spectrum, and we use it only to select and compare sources. For the absorbed spectrum of the unresolved emission (Section~\ref{sec:res:broad}), most photons arrive at energies where the effective area is lower than at 4\,keV, so the true 2--8\,keV photon flux is about 1.5 times higher, and a flux of $10^{-6}$ in these units corresponds to an intrinsic 2--10\,keV luminosity of $\approx2.5\times10^{32}\,\mathrm{erg\,s^{-1}}$ at the Galactic center. These factors are computed with the response of the combined spectrum described below and vary with off-axis angle through the energy dependence of the vignetting. The list has 139 sources, 58 of them within $3'$ of GC\_3, and is complete to $\approx3\times10^{-7}$\,photons\,cm$^{-2}$\,s$^{-1}$ ($\approx8\times10^{31}\,\mathrm{erg\,s^{-1}}$). We also checked the deeper catalog from the many off-axis observations of the Sgr~A* field, which at GC\_3 ($7'$--$12'$ off axis) is reliable only above $\approx2.4\times10^{-6}$\,photons\,cm$^{-2}$\,s$^{-1}$.

The spectrum of the unresolved emission combines all 35 ACIS-I observations that cover part of the $3'$ circle (1.457\,Ms). We excluded the five sources within the circle that are brighter than $F_{\rm lim}=2.45\times10^{-6}$\,photons\,cm$^{-2}$\,s$^{-1}$ ($\approx6\times10^{32}\,\mathrm{erg\,s^{-1}}$) in either catalog, a limit reliable in all 35 observations. Fainter detected sources, which together contribute $\approx10\%$ of the stellar flux, remain in the unresolved emission. We exclude the bright sources so that the Chandra spectrum, and the emissivity derived from it, refer to a defined population: sources fainter than $F_{\rm lim}$, whose number is large enough that the spectrum does not depend on a few individual objects. Resolve cannot exclude them, because its point-spread function is as large as the field. The excluded sources have a 2--8\,keV flux equal to $f_b=4.3\%$ of the unresolved emission, so in the joint fit the stellar model is multiplied by $1+f_b$ for Resolve (Section~\ref{sec:ana:model}); we assume that they have the same spectrum as the unresolved emission. Spectra, area-weighted responses (\texttt{weight=yes}), and stowed-background spectra were extracted for each observation with \texttt{specextract} (CIAO 4.17 with CALDB 4.12.4; \citealt{Fruscione2006}) and combined with \texttt{combine\_spectra}. The combined spectrum has 406\,751 counts.

GC\_3 lies near the edge of the ACIS-I array in most of these observations, so only part of the $3'$ circle was observed in each. The area-weighted response describes the observed part only. The combined spectrum corresponds to an exposure-weighted fraction of the circle, which we measure from the exposure masks of the individual observations: 0.505 by area, or 0.533 when weighted by the stellar surface density (Appendix~\ref{app:cov}). Section~\ref{sec:ana:model} compares these values with the normalization factor fitted to the Chandra spectrum.

The particle background was removed with stowed-instrument data, normalized in each observation, chip by chip, to the 9--12\,keV count rate. In the combined spectrum the scaled background exceeds the 9--12\,keV counts in the extraction region by 3\%, and it amounts to 58\% of the counts at 6--8\,keV. A small error in its normalization or spectral shape biases the Chandra spectrum above 6\,keV; Section~\ref{sec:ana:nxb} describes how we treat this.

\subsection{Stellar mass and kinematics}\label{sec:data:stars}

We describe the stellar mass along each line of sight with the Milky Way model of \citet{Hunter2024}, as implemented in AGAMA \citep{Vasiliev2019}: the nuclear star cluster \citep{Chatzopoulos2015}, the nuclear stellar disk \citep{Sormani2020}, the bar \citep{Sormani2022b}, and two exponential stellar disks with scale heights of 300 and 900\,pc.
Averaged over the $3'$ circle, GC\_3 has a stellar surface density $\Sigma_*=7.8\times10^4\,\Msun\,\mathrm{pc^{-2}}$, 76\% of it in the nuclear disk, 12\% in the bar, 8\% in the nuclear cluster, and 3\% in the Galactic disk. N2 and S2 have $\Sigma_*=8.5\times10^4$ and $1.18\times10^5\,\Msun\,\mathrm{pc^{-2}}$, with larger nuclear-cluster fractions (22\% and 35\%).

The reference for the X-ray line velocities is the mean line-of-sight velocity $v_*$ of the stars, weighted by mass along the whole line of sight, as the unresolved X-ray emission is. We take it from dynamical models of the stellar components, not from the velocities of individual stars, which sample mainly the near side of the disk because of extinction. For the nuclear stellar disk we use the self-consistent distribution-function model of \citet{Sormani2022}, which is fitted to the line-of-sight velocities and proper motions of its stars. We rebuilt the model with AGAMA \citep{Vasiliev2019} and computed the mass-weighted mean velocity and dispersion, projected through the disk, on a grid of points across each Resolve field. For GC\_3 the disk gives $-30\,\kms$, with a line-of-sight dispersion of $75\,\kms$; the mean varies by only $\pm4\,\kms$ across the field and differs by less than $1\,\kms$ from the value in the midplane at the same longitude. The disk holds 76\% of the stellar mass in this field. The other components have no fitted dynamical model at this position, so we bound their mean velocities. The stars of the nuclear cluster (8\%) rotate in the same sense as the disk; between no rotation and co-rotation with the disk their mean is $-15\pm15\,\kms$. The bar (12\%) rotates nearly as a solid body in the inner few degrees, with a gradient of order $10\,\kms$ per degree of longitude \citep{Kunder2012}, which gives $-2\pm2\,\kms$ at $l=-0.21^\circ$.
The Galactic disk (3\%) contributes no net velocity toward the center. The mass-weighted mean is $v_*=-24\,\kms$, and we adopt $v_*=-25\,\kms$. The bounds on the cluster and the bar change it by only $\pm1.2$ and $\pm0.2\,\kms$. The larger uncertainty is that of the disk model itself. We allow $\pm10\,\kms$, a third of its value, for the mean velocity of the disk at this position, which with the disk's mass fraction gives $\pm8\,\kms$ for $v_*$.
The velocities are relative to Sgr~A*, whose velocity in the local standard of rest we take as zero.

N2 and S2 lie close to the minor axis, where rotation contributes little to the line-of-sight velocity. The disk model gives $-1\,\kms$ for both, with a dispersion of 77--79\,$\kms$, and we adopt $v_*=-2\,\kms$ with the same $\pm8\,\kms$.

\section{Spectral analysis}\label{sec:ana}

The analysis has three parts. A broadband model of the 2--10\,keV spectrum of GC\_3 (Sections~\ref{sec:ana:abs}--\ref{sec:ana:nxb}) gives the luminosity per unit stellar mass and the composition of the unresolved emission. The same stellar spectrum, scaled by the stellar mass, is then used to separate the stellar and diffuse emission of N2 and S2 (Section~\ref{sec:ana:diffuse}). A model of the 5.6--8\,keV Resolve spectrum with individual Gaussian lines (Section~\ref{sec:ana:lines}) gives line fluxes, widths, and velocities that do not depend on a plasma model. All fits are made with XSPEC \citep{Arnaud1996} through its Python interface and use the C statistic \citep{Cash1979}, the likelihood appropriate for Poisson counts; with a background spectrum, XSPEC applies its W-statistic form, which treats the background counts as Poisson data as well. The Resolve spectra are fitted with their optimal binning and the Chandra spectrum in its native 14.6\,eV channels.
 Uncertainties are $1\sigma$ intervals from the profile likelihood: for each parameter, the range over which $C$ rises by $\Delta C=1$ from its minimum while all other parameters are refitted (the XSPEC \texttt{error} command). This interval is a 68\% confidence interval when the likelihood is close to Gaussian near its peak \citep{Cash1979}; Section~\ref{sec:ana:lines} tests it with simulations.

\subsection{Absorption of the stars}\label{sec:ana:abs}

The stars and the absorbing gas are mixed along the line of sight, and the dense gas of the Central Molecular Zone is clumpy. A single foreground column is therefore not a good description of the absorption of the stellar emission. We use instead
\begin{equation}
T(E)=\sum_k W_k\,\left\langle \exp\left[-\sigma(E)\,f_k\,N_{\rm fg}\,X\right]\right\rangle_X . \label{eq:starabs}
\end{equation}
Here $W_k$ is the fraction of the stellar mass in the field at positions where the gas in front amounts to a fraction $f_k$ of the total column to the Galactic center; both come from the \citet{Hunter2024} stars and the smooth gas model of \citet{McMillan2017}. $N_{\rm fg}$ is the absorbing column to the Galactic center, and $X$ is a log-normal factor with median 1 and dispersion $\sigma_{\ln N}$ that describes, phenomenologically, the variation of that column across the field. $\sigma(E)$ is the photoabsorption cross section per H atom \citep{Wilms2000,Verner1996} for the abundances of \citet{Lodders2009}.

The weights matter little for GC\_3: 97\% of its stars lie behind 92--108\% of the full column, so in practice $N_{\rm fg}$ and $\sigma_{\ln N}$ are the median and spread of the column in front of the nuclear stars. The spread matters most for the soft emission: through the thinner parts of the screen, emission below $\sim$4\,keV escapes that a uniform column of the same median would block. The Fe\,K lines are affected much less. A change of $10^{23}\,\mathrm{cm^{-2}}$ in the column changes each line flux by 13\% and the Fe\,XXVI/Fe\,XXV ratio by only $\approx1\%$. The smooth gas model itself gives only $\approx4\times10^{22}\,\mathrm{cm^{-2}}$ to the Galactic center and is used only for the weights. We implemented Equation~(\ref{eq:starabs}) as a multiplicative XSPEC table model (\texttt{starabs}), available from the authors on request.

\subsection{Broadband spectral model}\label{sec:ana:model}

The model contains five components:
\begin{enumerate}
\item \textit{CVs.} The post-shock gas of an accreting WD cools from the shock temperature toward the WD surface, so each CV, and a population of CVs, emits over a range of temperatures. We describe this with \texttt{vlntd}, a sum of optically thin plasma spectra (APEC; \citealt{Smith2001,Foster2012}) whose emission measure is distributed log-normally in temperature, with mean $T_{\rm mean}$ and dispersion $\sigma$ in decades \citep{Cheng2021,Luan2025}. The Fe abundance is free; $\sigma$ is limited to $\le0.4$\,dex.
\item \textit{ABs.} Coronally active binaries emit softer spectra, which we describe with a single-temperature APEC plasma with abundances fixed at 0.5 solar. Stellar coronae are commonly metal-poor relative to the photosphere, and the choice matters little here, because the ABs contribute at most 13\% of the 5--8\,keV emission.
\item \textit{Fe fluorescence.} The Fe\,I K$\alpha_1$, K$\alpha_2$ (2:1), and K$\beta$ lines are modeled as Gaussians with free flux and energy. Section~\ref{sec:disc:refl} discusses their origin. We do not include a Compton-reflected continuum, which the data do not require (Appendix~\ref{app:tests}).
\item \textit{Soft plasma.} Both spectra contain soft emission below 3\,keV that does not come from the stars in the field and is mostly foreground or diffuse emission along the line of sight. We describe it with a $kT\approx0.6$\,keV plasma behind its own absorbing column, which is fitted. It contributes less than 1\% of the counts above 5\,keV.
\item \textit{Cosmic X-ray background (CXB).} A power law of photon index 1.4 with fixed normalization, absorbed by twice $N_{\rm fg}$; it contributes about 1\% of the 2--10\,keV counts.
\end{enumerate}
The CV and AB components are absorbed by Equation~(\ref{eq:starabs}) and share one velocity shift and one Gaussian broadening. Resolve (2--10\,keV) and Chandra (1.5--8\,keV) are fitted jointly with a single model normalized to the $3'$ circle. The stellar components are multiplied by $1+f_b=1.043$ for Resolve to include the excluded sources. For Chandra the model is multiplied by a free factor, which should equal the observed fraction of the circle, weighted by the stellar surface density (Section~\ref{sec:data:chandra}; Appendix~\ref{app:cov}). We leave it free because Resolve sees the whole field and so sets the normalization without a coverage correction, while Chandra mainly constrains the spectral shape; the fitted factor then tests the coverage and the cross-calibration of the two instruments (Appendix~\ref{app:cov}).

\subsection{The Chandra particle background}\label{sec:ana:nxb}

The particle background of the combined Chandra spectrum is uncertain by a few percent (Section~\ref{sec:data:chandra}), and that uncertainty matters above 6\,keV. Two effects contribute. The background varies with position on the chips, so the stowed spectrum extracted from the same chip region need not match the local 9--12\,keV rate, and the shape of the instrumental lines at 7.47\,keV (Ni K$\alpha$) and 9.71\,keV (Au L$\alpha$) also varies with position and epoch.
We therefore scale the background by a factor $f_{\rm NXB}$ and choose the value that fits best. The fit improves from $f_{\rm NXB}=1$ to a minimum at $f_{\rm NXB}=$ \NXBA, close to the value of 0.97 at which the background matches the 9--12\,keV counts (Appendix~\ref{app:tests}). We adopt $f_{\rm NXB}=$ \NXBA. The Resolve spectrum, whose background is only 4\% of the counts in the Fe\,K band, is not affected by this choice.

\subsection{Stellar and diffuse emission of N2 and S2}\label{sec:ana:diffuse}

N2 and S2 contain diffuse emission that GC\_3 lacks, so their spectra need a second term. We fit the 2--10\,keV Resolve spectrum of each field with the stellar emission of GC\_3 plus one diffuse plasma.

The stellar term is fixed by GC\_3. It consists of the CV and AB components with the spectral shapes, relative normalization, and line broadening of the adopted GC\_3 model. Its normalization is the GC\_3 value scaled by $\Sigma_*$ (Table~\ref{tab:obs}) and by $1+f_b$, and its velocity is the GC\_3 value shifted by the difference in $v_*$. It is absorbed according to Equation~(\ref{eq:starabs}), with $N_{\rm fg}$ free, $\sigma_{\ln N}$ fixed at the GC\_3 value, and the weights of GC\_3. The Fe\,I lines have free flux, energy, and width, the CXB is treated as in GC\_3, and the stray light is part of the background (Section~\ref{sec:data:stray}). These fits use the $3'$ ARF (Section~\ref{sec:data:arf}), with which the fixed stellar term is about 8\% lower than the same emissivity would give; the test with a free stellar normalization, below, covers this difference.

The diffuse term is an optically thin plasma in collisional ionization equilibrium (CIE) behind its own uniform absorbing column. Its temperature, velocity, Gaussian line width, and normalization are free, as are two abundances, one for the elements from Si to Ca and one for Fe and Ni.

We tested this description in five ways:
\begin{itemize}
\item \textit{Recombining plasma.} The CIE plasma is replaced by a plasma out of ionization equilibrium (\texttt{vrnei} in XSPEC): gas at electron temperature $kT$ whose ions were initially in equilibrium at a higher temperature $kT_{\rm init}$ and have since recombined for an ionization timescale $\tau=\int n_e\,dt$. This is the state reported for the gas of Sgr~A~East \citep{Ono2019,XrismCollaboration2025b} and for plasma south of the Galactic center \citep{Nakashima2013}.
\item \textit{Relic of a past outburst of Sgr~A*.} The CIE plasma is replaced by a model of gas that was photoionized by an outburst of Sgr~A* and has been recombining since. The model, computed for the gas of Sgr~A~East with the method of \citet{Zhang2019}, has two parameters, the luminosity of the outburst and the time since it ended.
\item \textit{Recombination edges.} A recombining plasma with cold electrons emits narrow radiative recombination continua above the ionization edges of Fe\,XXV (8.828\,keV) and Fe\,XXVI (9.278\,keV). We searched for them in the 7.7--10\,keV spectra with an absorbed power law, Gaussian lines of Fe and Ni, and the two edges (\texttt{redge}) at electron temperatures of 0.05, 0.1, 0.2, and 0.5\,keV.
\item \textit{Nonthermal continuum.} A power law with free index and normalization is added.
\item \textit{Stellar normalization.} The normalization of the stellar term is left free.
\end{itemize}

\subsection{Line fluxes and velocities}\label{sec:ana:lines}

To measure the lines without depending on a plasma model, we fit the 5.6--8.0\,keV Resolve spectrum of each field with an absorbed power-law continuum and Gaussian lines. In XSPEC terms the model is \texttt{TBabs*(powerlaw + vmshift*gsmooth*(gaussian + ...))}, with one \texttt{vmshift} (velocity) and one \texttt{gsmooth} (width, constant in velocity) for each ion and zero-width Gaussians at the laboratory energies. Each ion has one velocity and one width: Fe\,I (K$\alpha_1$, K$\alpha_2$, K$\beta$), Fe\,XXV ($w$, $x$, $y$, $z$, and He$\beta$), and Fe\,XXVI (Ly$\alpha_1$, Ly$\alpha_2$, and the nearby Ni\,XXVII $w$ line). The fluxes of $w$, $x$, $y$, $z$, He$\beta$, Ly$\alpha_1$, and Fe\,I K$\alpha_1$ are free; the others are tied to them by fixed ratios. Because a velocity shift can be traded against a re-identification of the closely spaced Fe\,XXV lines (600--2800\,$\kms$ apart), each fit is started from a grid of velocities and the best solution is kept.

In N2 and S2 the lines of interest are those of the stars. We therefore add the counts predicted by the best-fit diffuse plasma of Section~\ref{sec:ana:diffuse} to the background of these two fields, as we do for the stray light. The Gaussian lines then measure the stellar emission alone, to the extent that the CIE plasma describes the diffuse emission in the Fe\,K band.

The Gaussian model is a measuring tool, not a physical description, and it has a small bias. A real plasma emits weak dielectronic satellite lines on the low-energy side of the Fe\,XXV and Fe\,XXVI lines. The Gaussian model has no such lines, so each Gaussian absorbs the satellites next to it, and its fitted centroid shifts to the red.

We measured this bias with simulations that use two different models, one to make the spectra and one to fit them. The spectra are made with a thermal plasma model, which contains all the satellite lines: the stellar template, that is, the CV and AB components of the broadband model (APEC-based; Section~\ref{sec:ana:model}), set at zero velocity, broadened by a Gaussian of width $\sigma_v$, and folded through the GC\_3 response with its background. These spectra are then fitted with the Gaussian model, exactly as the data are. Because the input velocity is zero, the velocity that the fit returns is the bias, which we subtract from the velocity measured in the data. The two models need not agree with each other: the simulation asks how far the simple model errs when the truth is a thermal plasma. The correction therefore depends on the plasma model assumed, which we test with other models below.

We do not measure the velocities with the thermal model itself, because it fixes the ratios of the lines. In GC\_3 the measured ratio of the forbidden and intercombination lines to the resonance line is higher than in the template (Section~\ref{sec:res:ratios}), and a model with fixed ratios compensates for such a mismatch by shifting all lines to the red: the broadband fit returns a common velocity of $+150\,(+113,+210)\,\kms$. The Gaussian model leaves the line fluxes free, at the cost of the small, calibrated bias. Table~\ref{tab:bias} lists the results. Three dependences matter:
\begin{itemize}
\item On the plasma model, only weakly: for noiseless spectra of very high depth the bias is $+17$ to $+44\,\kms$ for the template, isobaric cooling flows, and single-temperature plasmas. We adopt $\pm10\,\kms$ as a systematic error.
\item On the depth of the spectrum. At the depth of GC\_3 the bias is larger ($+61$ and $+46\,\kms$ for Fe\,XXV and Fe\,XXVI) than for the same spectrum at very high depth. Spectra of expected counts and the means of 25 Poisson realizations agree, and the expected-count result is the same with and without the NXB spectrum, with and without the optimal binning, and with a convergence criterion tightened a thousandfold, so neither the noise, the background, the binning, nor the minimizer is the cause. With the exposure raised by factors of 100 and 1000, the expected-count fit gives $+60$, $+40$ and $+44$, $+29\,\kms$. We have not identified the origin of this dependence. Because the data are fitted with the same procedure, we calibrate the procedure at the depth of each field; a tighter convergence criterion changes the measured velocities of GC\_3 by less than $0.1\,\kms$.
\item On the line width: for Fe\,XXVI it increases from $+27\,\kms$ at $\sigma_v=300\,\kms$ to $+60\,\kms$ at $540\,\kms$.
\end{itemize}
We therefore correct each ion in each field with the expected-count bias for its own width (Table~\ref{tab:bias}): $+61$ and $+27\,\kms$ for Fe\,XXV and Fe\,XXVI in GC\_3 (widths 386 and 297\,$\kms$), $+61$ and $+53\,\kms$ in N2 (widths 388 and 447\,$\kms$), and $+38$ and $+27\,\kms$ in S2 (widths 246 and 246\,$\kms$). The Poisson realizations at the depth of N2 and S2 are consistent with these values within their errors of $\pm15\,\kms$. Fe\,I K$\alpha$ has no satellites: with the three Fe\,I lines added to the template at rest, the fit returns $-5\,\kms$ and the input width, so we apply no correction.

The same Poisson realizations test the uncertainties. At the depth of GC\_3 the recovered velocities scatter by 37--44\,$\kms$ (Fe\,XXV) and 53--61\,$\kms$ (Fe\,XXVI) in two sets of 25 realizations, close to the $\Delta C=1$ errors of the data ($\approx50\,\kms$). The profile-likelihood errors of the velocities are therefore realistic. For an input width of $\sigma_v=380\,\kms$, the fitted widths are $435\pm32\,\kms$ for Fe\,XXV and $416\pm67\,\kms$ for Fe\,XXVI (median and half of the 16--84\% range). The model thus overestimates the widths by 40--55\,$\kms$, because the template includes thermal broadening (110--150\,$\kms$ for Fe at 7--13\,keV) in addition to $\sigma_v$, and the unresolved satellite lines broaden each line further.
The scatter of the Fe\,XXV width matches its $\Delta C=1$ error, but that of Fe\,XXVI is 1.6 times its $\Delta C=1$ error ($\approx\pm42\,\kms$). The realizations also give $G=0.83\pm0.11$ for the template, a scatter smaller than the error of the measured $G$.

\begin{deluxetable}{lcc}
\tablecaption{Velocity bias of the line model\label{tab:bias}}
\tablehead{\colhead{Reference spectrum} & \colhead{Fe\,XXV} & \colhead{Fe\,XXVI}}
\startdata
\multicolumn{3}{l}{Noiseless, very high depth, $\sigma_v=380\,\kms$:} \\
\quad Stellar template & $+44$ & $+29$ \\
\quad Cooling flows, 20--40\,keV & $+31$ to $+32$ & $+27$ to $+32$ \\
\quad Single temperature, 7.5\,keV & $+17$ & $+37$ \\
\multicolumn{3}{l}{Template, expected counts at the GC\_3 depth:} \\
\quad $\sigma_v=260\,\kms$ & $+38$ & $+27$ \\
\quad $\sigma_v=300\,\kms$ & \nodata\tablenotemark{a} & $+27$ \\
\quad $\sigma_v=340\,\kms$ & $+55$ & $+40$ \\
\quad $\sigma_v=380\,\kms$ & $+61$ & $+46$ \\
\quad $\sigma_v=425\,\kms$ & $+64$ & $+51$ \\
\quad $\sigma_v=540\,\kms$ & $+67$ & $+60$ \\
\multicolumn{3}{l}{Template, mean of 25 Poisson realizations, $380\,\kms$:} \\
\quad GC\_3 depth & $+67\pm7$ & $+48\pm11$ \\
\quad N2/S2 depth & $+54\pm15$ & $+46\pm15$ \\
\enddata
\tablenotetext{a}{The fit chooses a different decomposition of the Fe\,XXV complex.}
\tablecomments{Velocities (km\,s$^{-1}$) returned by the line model for spectra at rest. The expected-count and Poisson spectra include the NXB. The scatter of the Poisson realizations is 37 and 53\,$\kms$ at the GC\_3 depth and 76\,$\kms$ for both ions at the N2/S2 depth.}
\end{deluxetable}

\subsection{Systematic uncertainties of the velocities}\label{sec:ana:sys}

A velocity offset from the stars has four systematic errors (Table~\ref{tab:sys}): the absolute energy scale of Resolve ($\pm0.3$\,eV at 5.4--8\,keV, or $\pm13$--$14\,\kms$ at the Fe\,K lines; \citealt{Eckart2024}),
the bias correction ($\pm10\,\kms$), the stellar reference velocity ($\pm8\,\kms$; Section~\ref{sec:data:stars}), and the choice of line model. The last term is $\pm10\,\kms$ for Fe\,I and Fe\,XXV and $\pm20\,\kms$ for Fe\,XXVI, whose velocity depends on the assumed ratio of the Ly$\alpha$ doublet. We fix Ly$\alpha_2$/Ly$\alpha_1$ at its optically thin value of 0.5. With the ratio fixed at 0.6, 0.7, 0.8, and 1.0 instead, the Fe\,XXVI velocity of GC\_3 falls from $+143$ to $+131$, $+124$, $+118$, and $+107\,\kms$, and $C$ changes by $-1.4$, $-1.9$, $-1.7$, and $-0.1$; the data mildly prefer a ratio near 0.7 but do not exclude 0.5.
Together the four terms amount to $\approx\pm20\,\kms$ ($\pm27\,\kms$ for Fe\,XXVI). They are common to all fields and do not average down when fields are combined. The energy-scale term largely cancels in the difference between two ions, and the stellar reference cancels exactly; the difference carries $\approx\pm14\,\kms$ ($\pm22\,\kms$ when Fe\,XXVI is one of them).

\begin{deluxetable}{lc}
\tablecaption{Systematic uncertainties of the velocity offsets\label{tab:sys}}
\tablehead{\colhead{Source} & \colhead{km\,s$^{-1}$}}
\startdata
Energy scale ($\pm0.3$\,eV) & $\pm13$--14 \\
Bias correction & $\pm10$ \\
Stellar reference velocity & $\pm8$ \\
Line model & $\pm10$ ($\pm20$ for Fe\,XXVI) \\
Total, offset from the stars & $\approx\pm20$ ($\pm27$ for Fe\,XXVI) \\
Total, difference between ions & $\approx\pm14$ ($\pm22$ with Fe\,XXVI) \\
\enddata
\end{deluxetable}

\subsection{Hard X-ray intensity per unit stellar mass}\label{sec:ana:map}

To see how much of the hard X-ray emission of the wider region the stellar emission calibrated in GC\_3 accounts for, we compare the Chandra 6--9\,keV intensity with the stellar surface density. We use the 6--9\,keV image of the mosaic of \citet{Wang2022} shown in Figure~\ref{fig:layout}a, which is corrected for exposure and has the particle background subtracted.
A median filter $1'$ wide removes most detected point sources while keeping structure on larger scales, and a $3'$ boxcar, matched to the Resolve field, smooths the result (\texttt{median\_filter} and \texttt{uniform\_filter} of SciPy). Dividing by $\Sigma_*$, smoothed with the same boxcar, of the \citet{Hunter2024} model and normalizing to the value in GC\_3 gives the intensity per unit stellar mass relative to the calibrated stellar emission. A value of 1 means that the stars, with the emissivity and spectrum measured in GC\_3, account for the 6--9\,keV emission. The band contains the Fe\,K lines and the continuum in which the stellar emission dominates GC\_3 (Section~\ref{sec:res:broad}); it also contains the Fe\,I K$\alpha$ line of the X-ray reflection nebulae. The ratio assumes the foreground absorption of GC\_3; a column larger by $10^{23}\,\mathrm{cm^{-2}}$ would lower it by $\approx15\%$.

\section{Results}\label{sec:res}

\subsection{The unresolved stellar emission of GC\_3}\label{sec:res:broad}

Table~\ref{tab:broad} lists the parameters of the adopted broadband model, with statistical errors and the systematic ranges from the alternative fits of Appendix~\ref{app:tests}, and Figure~\ref{fig:broad} shows the spectra. The fit gives \CdofA. The CVs dominate the stellar emission above 5\,keV, with $T_{\rm mean}=$ \TmA\,keV and Fe abundance \FeA\ solar. The ABs contribute \ABA\ of the intrinsic (absorption-corrected) 2--10\,keV stellar flux. This share is poorly constrained, because the AB and CV spectra differ mainly below 3\,keV, where the soft plasma also contributes; across the alternative fits it ranges over \ABrange. The foreground column is $N_{\rm fg}=$ \NfgA\,$\times10^{22}\,\mathrm{cm^{-2}}$ with a log-normal spread of \sigNA; these two parameters are set mainly by the curvature of the 3--6\,keV continuum.

The intrinsic luminosity of the unresolved emission per unit stellar mass is $L_{2-10}/M_*=$ \LtenA\ and $L_{5-8}/M_*=$ \LfiveA\ (in $10^{27}\,\mathrm{erg\,s^{-1}}\,\Msun^{-1}$). The 5--8\,keV value does not depend on the soft components: among the alternative fits without a reflection continuum it ranges over 2.8--3.6, against 8.5--10.9 for 2--10\,keV, and the ABs contribute at most 13\% of it. The fit is not formally acceptable ($C$ exceeds its expectation by $\approx8\sigma$); the residuals are 3--9\% in broad bands (Resolve data/model: 1.09 at 2--3\,keV, 0.97 at 3--6.2\,keV, 1.07--1.08 at 6.2--7.2\,keV, and 0.97 above; Chandra within 4\% everywhere), comparable to the calibration uncertainties of the two instruments.
 Including the sources excluded from the Chandra spectrum would raise both values by 4\%.

\begin{deluxetable}{lcc}
\tablecaption{Adopted broadband model of GC\_3\label{tab:broad}}
\tablehead{\colhead{Parameter} & \colhead{Value} & \colhead{Systematic range}}
\startdata
$N_{\rm fg}$ ($10^{22}\,\mathrm{cm^{-2}}$) & \NfgA & 11.9--20.5 \\
$\sigma_{\ln N}$ & \sigNA & 0.88--1.13 \\
CV $T_{\rm mean}$ (keV) & \TmA & 7.3--8.9 \\
CV $\sigma$ (dex) & \sigTA & 0.01--0.40 \\
CV Fe (solar) & \FeA & 1.1--1.8 \\
AB $kT$ (keV) & \ABkTA & 0.6--2.1 \\
AB share & \ABA & \ABrange \\
$L_{2-10}/M_*$ ($10^{27}\,\mathrm{erg\,s^{-1}}\,\Msun^{-1}$) & \LtenA & 6.5--10.9 \\
$L_{5-8}/M_*$ ($10^{27}\,\mathrm{erg\,s^{-1}}\,\Msun^{-1}$) & \LfiveA & 2.3--3.6 \\
Chandra background scale $f_{\rm NXB}$ & \NXBA\ (fixed) & 0.94--1.0 \\
Chandra normalization factor & $0.554\pm0.010$ & 0.505--0.554 \\
$C$/dof & \CdofA & \nodata \\
\enddata
\tablecomments{Errors are $1\sigma$ ($\Delta C=1$); the CV dispersion is at its upper bound, and the errors of the luminosities follow from those of the CV and AB normalizations. The systematic range is the spread among the alternative fits of Appendix~\ref{app:tests} (Table~\ref{tab:tests}): Chandra background scale 0.94--1.0, Chandra normalization fixed at 0.533 or 0.505 (Appendix~\ref{app:cov}), and a reflection continuum added. AB share: fraction of the intrinsic (absorption-corrected) 2--10\,keV flux of the stellar emission (CVs plus ABs) that comes from the ABs. $L$: intrinsic luminosity of the unresolved stellar emission (sources fainter than $F_{\rm lim}$, or $\approx6\times10^{32}\,\mathrm{erg\,s^{-1}}$; Section~\ref{sec:data:chandra}) per unit stellar mass of the \citet{Hunter2024} model. Abundances relative to \citet{Lodders2009}.}
\end{deluxetable}

\begin{figure}
\centering
\includegraphics[width=\columnwidth]{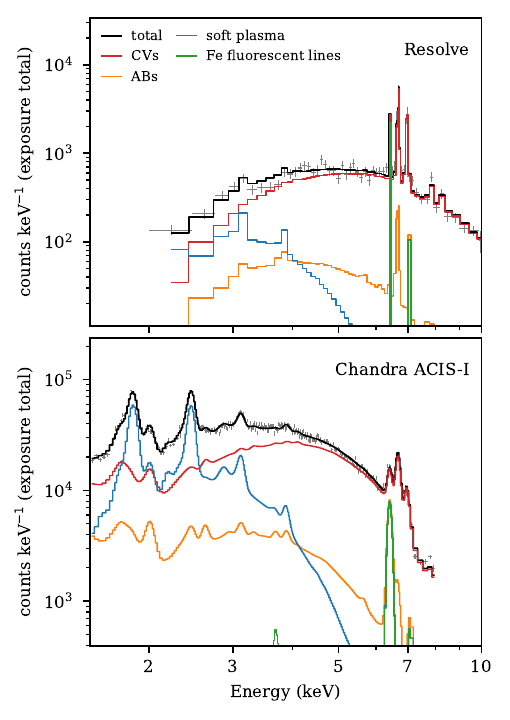}
\caption{Adopted broadband model of the unresolved emission of GC\_3 (Table~\ref{tab:broad}): Resolve (top, 2--10\,keV) and Chandra ACIS-I (bottom, 1.5--8\,keV) spectra, grouped for display, with the total model (black) and its components: CVs (red), ABs (orange), Fe fluorescent lines (green), and the soft plasma (blue). The CXB is below the plotted range.
\label{fig:broad}}
\end{figure}

\subsection{The diffuse plasma of N2 and S2}\label{sec:res:diffuse}

The stellar emission of GC\_3, scaled by $\Sigma_*$, does not describe N2 or S2 by itself ($C$/dof\,=\,1883.2/1681 and 2113.1/1763). It leaves an excess at 2.3--4\,keV and, in the Fe\,K band, at 6.50--6.62\,keV, just below the Fe\,XXV forbidden line. One CIE plasma removes both. With its seven parameters $C$ falls by 50 in N2 and by 214 in S2 (Table~\ref{tab:diffuse}), and the residuals in the bands of the Fe\,XXV lines drop to about $1\sigma$ or less.

The plasma has the same temperature, 1.0\,keV, and the same absorbing column, $7\times10^{22}\,\mathrm{cm^{-2}}$, in the two fields. Its emission measure in S2 is 2.7 times that in N2. The abundances are 0.3--0.4 solar for Si to Ca and about 1.9 solar for Fe; the Fe value rests on the Fe\,K emission alone and is uncertain by a factor of 1.5.
At 1\,keV most of the Fe is in ions below He-like. The plasma therefore emits little in the Fe\,XXV resonance line and almost nothing in Fe\,XXVI; its Fe\,K emission consists mainly of the K$\alpha$ lines of Li-like and lower ions at 6.50--6.62\,keV and of the forbidden and intercombination lines of Fe\,XXV. In S2 it supplies 57\% of the model counts at 6.50--6.62\,keV, 38\% in the band of the forbidden line (6.62--6.65\,keV), 13\% in that of the resonance line (6.69--6.72\,keV), and 4\% at Fe\,XXVI Ly$\alpha$. In N2 these shares are 33\%, 16\%, 5\%, and 2\%. The lines of the S2 plasma have a width of $123\,(61$--$196)\,\kms$ and a velocity of $-23\,(-72,+20)\,\kms$; in N2 neither is constrained.

The tests of Section~\ref{sec:ana:diffuse} give the following.
\begin{itemize}
\item \textit{Recombining plasma.} In S2 the fit improves by $\Delta C=8.4$ for two more parameters, with $kT=0.93\,(0.88$--$0.98)$\,keV, $\tau=1.3\,(1.1$--$1.4)\times10^{12}\,\mathrm{cm^{-3}\,s}$, and $kT_{\rm init}$ at its upper bound; with $kT_{\rm init}$ fixed at 10\,keV the improvement is 5.5. This is a plasma close to equilibrium. In N2 the fit does not improve. A strongly over-ionized plasma is excluded in both fields: with $kT_{\rm init}=10$\,keV and $\tau\le3\times10^{11}\,\mathrm{cm^{-3}\,s}$, $C$ exceeds its CIE value by at least 57 in S2 and 27 in N2.
\item \textit{Recombination edges.} None is detected in any field; the largest improvement is $\Delta C=3.4$. For electron temperatures of 0.05--0.2\,keV the 90\% upper limits on the photon flux of the Fe\,XXV edge are (3.1--4.8)$\times10^{-6}$ in S2, $0.9\times10^{-5}$ in N2, and (3.4--8.2)$\times10^{-6}$\,photons\,cm$^{-2}$\,s$^{-1}$ in GC\_3. In S2 the limit is 3--5\% of the Fe\,XXV He$\alpha$ flux of the field.
\item \textit{Relic of an outburst.} The best fits lie at the edge of the model grid where the outburst leaves no trace (lowest luminosity or greatest age), and $C$ is higher than for the CIE plasma by 22 (S2) and 7 (N2); the plasma parameters of this model are those adopted for Sgr~A~East and are not fitted. For an age of 100\,yr, $C$ rises with the luminosity of the outburst: relative to $10^{39}\,\mathrm{erg\,s^{-1}}$, by 1.3 (S2) and 2.5 (N2) at $10^{40}$, by 17 and 12 at $10^{41}$, and by 65 and 30 at $10^{42}\,\mathrm{erg\,s^{-1}}$.
\item \textit{Nonthermal continuum.} A power law is not required. In S2 its normalization goes to zero. In N2 it lowers $C$ by 3.0 for two parameters with a photon index of 3.7, so it describes soft emission, not a hard continuum.
\item \textit{Stellar normalization.} Left free, the stellar term is 1.10 (S2) and 1.22 (N2) times the value scaled from GC\_3, after the correction for emission outside the field, with $\Delta C=0.5$ and 1.7 for one parameter. The scaling by $\Sigma_*$ is consistent with the data.
\end{itemize}
Two residuals remain: an excess at 7.7--8.0\,keV in S2 ($2.2\sigma$) and one at the S\,XV He$\alpha$ line in N2 ($2.4\sigma$). We adopt the CIE plasma as the description of the diffuse emission in both fields.

\begin{deluxetable}{lcc}
\tablecaption{Diffuse plasma of N2 and S2\label{tab:diffuse}}
\tablehead{\colhead{Parameter} & \colhead{Sgr A N2} & \colhead{Sgr A S2}}
\startdata
$kT$ (keV) & $1.01\,(0.95\mbox{--}1.08)$ & $1.02\,(0.97\mbox{--}1.06)$ \\
Column ($10^{22}\,\mathrm{cm^{-2}}$) & $7.0\,(6.4\mbox{--}7.6)$ & $6.8\,(6.1\mbox{--}7.4)$ \\
Si--Ca (solar) & $0.41\,(0.34\mbox{--}0.49)$ & $0.27\,(0.22\mbox{--}0.34)$ \\
Fe (solar) & $1.9\,(1.4\mbox{--}2.6)$ & $1.8\,(1.3\mbox{--}2.7)$ \\
Emission measure ($10^{58}\,\mathrm{cm^{-3}}$) & $5.2\,(4.9\mbox{--}5.5)$ & $13.8\,(11.7\mbox{--}15.8)$ \\
$L_{2-10}$ ($10^{34}\,\mathrm{erg\,s^{-1}}$) & 7.7 & 18 \\
Velocity ($\kms$, LSR) & \nodata & $-23\,(-72,+20)$ \\
Line width $\sigma_v$ ($\kms$) & \nodata & $123\,(61\mbox{--}196)$ \\
$N_{\rm fg}$ of the stars ($10^{22}\,\mathrm{cm^{-2}}$) & $8.6\,(7.6\mbox{--}9.6)$ & $20.5\,(17.7\mbox{--}23.7)$ \\
$C$/dof & 1833.2/1674 & 1898.9/1756 \\
$C$/dof, stars only & 1883.2/1681 & 2113.1/1763 \\
\enddata
\tablecomments{CIE plasma added to the stellar emission of GC\_3 scaled by $\Sigma_*$ (Section~\ref{sec:ana:diffuse}); Resolve, 2--10\,keV. Errors are $1\sigma$ ($\Delta C=1$). The emission measure $\int n_e n_{\rm H}\,dV$ and the intrinsic luminosity refer to the $3'$ circle and include the correction for emission outside it (divided by 1.12 for N2 and 1.27 for S2; Section~\ref{sec:data:arf}). Abundances relative to \citet{Lodders2009}.}
\end{deluxetable}

\subsection{Fe K line fluxes, widths, and ratios}\label{sec:res:ratios}

\begin{figure}
\centering
\includegraphics[width=\columnwidth]{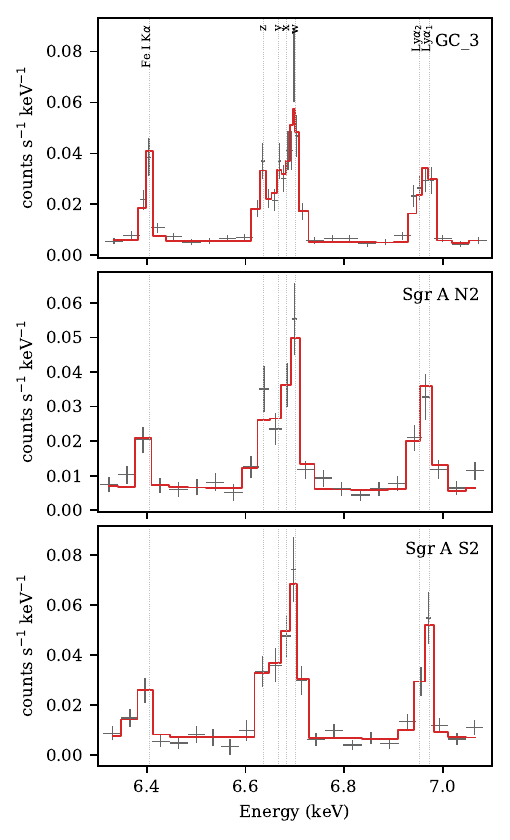}
\caption{Resolve spectra of GC\_3, Sgr~A~N2, and Sgr~A~S2 in the Fe\,K band (NXB subtracted, grouped for display), with the line model of Section~\ref{sec:ana:lines} (red; parameters in Table~\ref{tab:lines}). Dotted lines mark the rest energies of Fe\,I K$\alpha$, the Fe\,XXV $z$, $y$, $x$, and $w$ lines, and Fe\,XXVI Ly$\alpha_{1,2}$. For N2 and S2 the stray light and the diffuse plasma of Section~\ref{sec:res:diffuse} are subtracted as well.
\label{fig:fek}}
\end{figure}

Table~\ref{tab:lines} lists the line measurements, and Figure~\ref{fig:fek} shows the spectra with the line model. In GC\_3 the Fe\,XXVI Ly$\alpha$/Fe\,XXV He$\alpha$ flux ratio is $0.41\pm0.06$, which corresponds to an ionization temperature of $\approx7.4$\,keV for a single-temperature plasma. The ratio of the forbidden and intercombination lines to the resonance line, $G=(x+y+z)/w$, is $1.30\pm0.24$, about $2\sigma$ above the value of 0.81 for the stellar template. Against the continuum interpolated between the line-free bands 5.8--6.25 and 7.2--7.7\,keV, the equivalent widths are $670\pm80$\,eV for He$\alpha$ (290\,eV for $w$), $300\pm40$\,eV for Ly$\alpha$, and $115\pm20$\,eV for Fe\,I K$\alpha$. We compute them as line flux divided by this continuum, not with the XSPEC \texttt{eqwidth} command, which counts the neighboring lines within $\pm5\%$ of the line energy as continuum and so underestimates the equivalent widths in a blended complex by a factor of 2--2.5.

For N2 and S2, Table~\ref{tab:lines} lists the lines of the stars, measured after the stray light and the diffuse plasma of Section~\ref{sec:res:diffuse} are subtracted. Including the diffuse plasma in the background improves the line fit of S2 by $\Delta C=38$ with no additional parameter. The stellar lines of the two fields have ratios consistent with those of GC\_3: Ly$\alpha$/He$\alpha=0.50\pm0.11$ (N2) and $0.35\pm0.07$ (S2), and $G=0.96\pm0.40$ and $1.92\pm0.41$. The lines of N2 are broader than those of GC\_3, and the Fe\,XXV lines of S2 are narrower.

The line fluxes per unit stellar surface density compare the fields directly (Table~\ref{tab:lines}, last rows). Relative to GC\_3, N2 has $0.88\pm0.17$ times the Fe\,XXV flux per unit $\Sigma_*$, $1.06\pm0.20$ times the Fe\,XXVI flux, and $0.88\pm0.27$ times the Fe\,I K$\alpha$ flux. S2 has $0.91\pm0.13$, $0.77\pm0.15$, and $1.08\pm0.32$ times these. All six ratios are consistent with unity; the largest deviation, that of Fe\,XXVI in S2, is $1.5\sigma$.
Before the diffuse plasma is subtracted, the Fe\,XXV He$\alpha$ flux per unit $\Sigma_*$ is 1.04 (N2) and 1.23 (S2) times that of GC\_3; the diffuse plasma supplies 15\% and 26\% of the He$\alpha$ flux of the two fields, and the apparent excess of Fe\,XXV in S2 is diffuse. The stray light matters little for the lines: with or without the Fe lines of the two bright sources in its model, the line fluxes of S2 change by 10\% or less, and those of N2 by less than 2\%.
The total continuum, stellar plus diffuse, at 5.8--6.25\,keV per unit $\Sigma_*$ is $1.26\pm0.12$ (N2) and $1.11\pm0.10$ (S2) times that of GC\_3 after the stray light is subtracted (statistical errors).
The fluxes are observed values. The foreground columns fitted for the stars differ between the fields (16.0, 8.6, and $20.5\times10^{22}\,\mathrm{cm^{-2}}$ for GC\_3, N2, and S2; Tables~\ref{tab:broad} and \ref{tab:diffuse}), although in N2 and S2 they are fitted together with the diffuse plasma and are less certain. At 13\% per $10^{23}\,\mathrm{cm^{-2}}$ (Section~\ref{sec:ana:abs}), correcting for the fitted columns would lower the N2 fluxes per unit $\Sigma_*$ by about 10\% and raise those of S2 by about 6\%, within their errors.

\begin{deluxetable*}{lccc}
\tablecaption{Fe K line measurements\label{tab:lines}}
\tablehead{\colhead{Quantity} & \colhead{GC\_3} & \colhead{Sgr A N2} & \colhead{Sgr A S2}}
\startdata
\multicolumn{4}{l}{Line flux ($10^{-6}$\,photons\,cm$^{-2}$\,s$^{-1}$, observed):} \\
\quad Fe\,I K$\alpha_1$ & $6.2\pm1.0$ & $6.0\pm1.6$ & $10.2\pm2.5$\tablenotemark{a} \\
\quad Fe\,XXV $w$ & $21.5\pm2.7$ & $24.2\pm5.2$ & $23.4\pm3.8$ \\
\quad Fe\,XXV $x$ & $5.8\pm2.6$ & $<6.1$\tablenotemark{b} & $12.2\pm3.5$ \\
\quad Fe\,XXV $y$ & $10.2\pm2.1$ & $11.7\pm4.6$ & $17.0\pm3.7$ \\
\quad Fe\,XXV $z$ & $12.1\pm1.8$ & $11.6\pm3.1$ & $15.6\pm3.4$ \\
\quad Fe\,XXV He$\beta$ & $3.3\pm1.3$ & $1.7\pm1.8$ & $5.3\pm2.2$ \\
\quad Fe\,XXVI Ly$\alpha_1$ & $13.6\pm1.5$ & $15.7\pm2.4$ & $15.8\pm2.5$ \\
\multicolumn{4}{l}{Line width $\sigma_v$ (km\,s$^{-1}$):} \\
\quad Fe\,I & $104\,(63\mbox{--}146)$ & $113\,(58\mbox{--}177)$ & \nodata\tablenotemark{a} \\
\quad Fe\,XXV & $386\,(351\mbox{--}425)$ & $456\,(290\mbox{--}546)$ & $246\,(215\mbox{--}282)$ \\
\quad Fe\,XXVI & $297\,(260\mbox{--}343)$ & $447\,(366\mbox{--}550)$ & $246\,(198\mbox{--}315)$ \\
\multicolumn{4}{l}{Ratios:} \\
\quad Ly$\alpha$/He$\alpha$ & $0.41\pm0.06$ & $0.50\pm0.11$ & $0.35\pm0.07$ \\
\quad $G=(x+y+z)/w$ & $1.30\pm0.24$ & $0.96\pm0.40$\tablenotemark{b} & $1.92\pm0.41$ \\
\multicolumn{4}{l}{Flux per unit $\Sigma_*$, relative to GC\_3:} \\
\quad Fe\,I K$\alpha$ & 1 & $0.88\pm0.27$ & $1.08\pm0.32$\tablenotemark{a} \\
\quad Fe\,XXV He$\alpha$ ($w+x+y+z$) & 1 & $0.88\pm0.17$ & $0.91\pm0.13$ \\
\quad Fe\,XXVI Ly$\alpha$ & 1 & $1.06\pm0.20$ & $0.77\pm0.15$ \\
\enddata
\tablenotetext{a}{The Fe\,I line of S2 is detected in flux, but its centroid and width are not constrained (the fit places it at $+510\,\kms$ with $\sigma_v\approx490\,\kms$); it is not used for velocities. Its flux equals the GC\_3 value scaled by $\Sigma_*$, consistent with a stellar origin of the line.}
\tablenotetext{b}{The $x$ line of N2 goes to zero; the upper limit is $1\sigma$. The Fe\,XXV fluxes and width of N2 are from the fit with free line ratios; its adopted velocity (Table~\ref{tab:vel}) is from the fit with the line ratios of GC\_3.}
\tablecomments{Line model of Section~\ref{sec:ana:lines}. For N2 and S2 the stray light and the diffuse plasma (Table~\ref{tab:diffuse}) are in the background, so the values are those of the stellar emission. Fluxes refer to the circle of radius $3'$ around each pointing and include the correction for emission outside it (divided by 1.07; Section~\ref{sec:data:arf}). Flux errors are $1\sigma$ from the fit covariance; widths are $\Delta C=1$ ranges, which simulations show to be realistic for Fe\,XXV but 1.6 times too small for Fe\,XXVI; the fitted widths exceed the intrinsic ones by 40--55\,$\kms$ (Section~\ref{sec:ana:lines}). Ly$\alpha$ includes Ly$\alpha_2$ ($=0.5\,$Ly$\alpha_1$); He$\alpha=w+x+y+z$. $\Sigma_*=7.8$, 8.5, and $11.8\times10^4\,\Msun\,\mathrm{pc^{-2}}$ for GC\_3, N2, and S2.}
\end{deluxetable*}

\subsection{Line velocities}\label{sec:res:vel}

\begin{figure}
\centering
\includegraphics[width=\columnwidth]{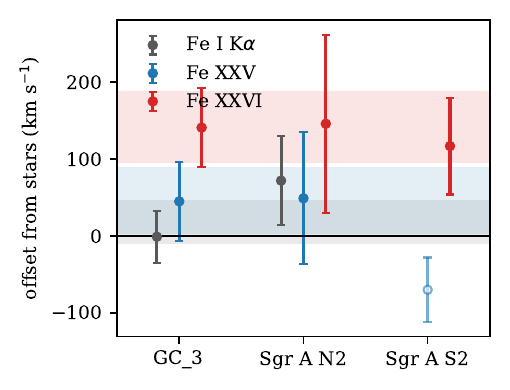}
\caption{Velocity offsets of Fe\,I K$\alpha$ (gray), Fe\,XXV (blue), and Fe\,XXVI (red) from the stars, after the bias correction ($1\sigma$ statistical errors). Shaded bands are the weighted means of GC\_3 and N2. The open symbol (Fe\,XXV in S2) depends on the model of the diffuse plasma and is not used; Fe\,I is not measured in S2.
\label{fig:offsets}}
\end{figure}

Table~\ref{tab:vel} lists the line velocities and their offsets from the stars, and Figure~\ref{fig:offsets} shows the offsets. GC\_3 is the reference field: it requires no second line component (Section~\ref{sec:res:narrow}), it has no stray light or diffuse plasma to subtract, and its exposure is the longest. N2 and S2 test the result closer to Sgr~A*.

In GC\_3 each line has a single likelihood minimum. Relative to the stars, Fe\,I K$\alpha$ is at $-1\pm34$, Fe\,XXV at $+45\pm51$, and Fe\,XXVI at \XXVIgc\,$\kms$. Only Fe\,XXVI is significantly shifted, by 2.8$\sigma$ (2.4$\sigma$ including the systematic error).

In N2 and S2 the Fe\,XXVI line also has a single minimum for the adopted doublet ratio, at offsets of $+146\pm116$ and $+117\pm63\,\kms$, consistent with GC\_3. The diffuse plasma emits almost no Fe\,XXVI, so these values do not depend on its subtraction. In N2, however, the Fe\,XXVI velocity depends strongly on the assumed Ly$\alpha_2$/Ly$\alpha_1$ ratio: it falls by about $270\,\kms$ as the ratio goes from 0.5 to 1.0, with $C$ lower by only 2.2. The N2 value therefore adds little, and the combined Fe\,XXVI offset below rests on GC\_3.

The Fe\,XXV complex is harder to measure in these shorter exposures. In N2, with all line fluxes free, two solutions at $+217$ and $-430\,\kms$ differ by only $\Delta C=2.0$, because the velocity can be traded against the line identifications; the negative one has almost no resonance line. Fixing the Fe\,XXV line ratios to those of GC\_3 leaves a single minimum at \NtwoXXV\,$\kms$, with $C$ higher by only 0.9 for four fewer parameters, and excludes the negative solution ($\Delta C\approx25$). We adopt this value; its width, $388\,\kms$, equals that of GC\_3. In S2 the stellar Fe\,XXV lines are at $-34\,(-75,+9)\,\kms$, an offset of $-70\pm42\,\kms$ from the stars and $1.7\sigma$ below GC\_3; they are also narrower than in GC\_3 and have a higher $G$. The diffuse plasma supplies a quarter of the He$\alpha$ flux of S2, concentrated on the low-energy side of the complex, so the velocity of what remains depends on the model of that plasma; a recombining plasma, which the S2 spectrum mildly prefers, would remove more of the forbidden line. Light scattered from the region around Sgr~A*, which includes the over-ionized plasma of Sgr~A~East \citep{Ono2019,XrismCollaboration2025b}, may contribute as well (Section~\ref{sec:data:arf}). We do not use the Fe\,XXV velocity of S2.

We therefore combine GC\_3 and N2 for the mean offsets: \FeIpair\,$\kms$ (Fe\,I), \XXVpair\,$\kms$ (Fe\,XXV), and \XXVIpair\,$\kms$ (Fe\,XXVI). The Fe\,XXVI shift is significant at 3.0$\sigma$ (2.6$\sigma$ with the systematic error); adding S2 gives \XXVIall\,$\kms$. Fe\,XXVI exceeds Fe\,I by $+124\pm55\,\kms$ (2.1$\sigma$ with the systematic error) and Fe\,XXV by $+96\pm64\,\kms$ (1.4$\sigma$). These differences do not depend on $v_*$.

\begin{deluxetable*}{lcccccccc}
\tablecaption{Fe K line velocities (km\,s$^{-1}$, LSR) and offsets from the stars\label{tab:vel}}
\tablehead{\colhead{} & \colhead{} & \multicolumn{3}{c}{Line velocity $v$} & \colhead{} & \multicolumn{3}{c}{Offset $v-v_*-b$} \\ \cline{3-5} \cline{7-9}
\colhead{Field} & \colhead{$v_*$} & \colhead{Fe\,I} & \colhead{Fe\,XXV} & \colhead{Fe\,XXVI} & \colhead{} & \colhead{Fe\,I} & \colhead{Fe\,XXV} & \colhead{Fe\,XXVI}}
\startdata
GC\_3 & $-25$ & $-26\,(-61,+6)$ & $+81\,(+32,+133)$ & $+143\,(+95,+197)$ & & $-1\pm34$ & $+45\pm51$ & $+141\pm51$ \\
N2 & $-2$ & $+70\,(+16,+132)$ & \NtwoXXV\tablenotemark{a} & $+197\,(+80,+312)$ & & $+72\pm58$ & $+49\pm86$ & $+146\pm116$ \\
S2 & $-2$ & \nodata & $-34\,(-75,+9)$\tablenotemark{b} & $+142\,(+85,+211)$ & & \nodata & $-70\pm42$\tablenotemark{b} & $+117\pm63$ \\
\hline
GC\_3 + N2 & & & & & & \FeIpair & \XXVpair & \XXVIpair \\
All fields & & & & & & \nodata & \nodata & \XXVIall \\
\enddata
\tablenotetext{a}{With the Fe\,XXV line ratios fixed to those of GC\_3.}
\tablenotetext{b}{Depends on the model of the diffuse plasma that is subtracted; not used.}
\tablecomments{Velocities with $1\sigma$ ($\Delta C=1$) ranges. $b$ is the bias of the line model (Section~\ref{sec:ana:lines}): $+61$ and $+27$ (GC\_3), $+61$ and $+53$ (N2), and $+38$ and $+27\,\kms$ (S2) for Fe\,XXV and Fe\,XXVI, and 0 for Fe\,I. For N2 and S2 the stray light and the diffuse plasma are in the background. $v_*$ is the model value of Section~\ref{sec:data:stars}. The errors of the offsets are statistical; Table~\ref{tab:sys} gives the systematic errors, which include $\pm8\,\kms$ for $v_*$.}
\end{deluxetable*}

\subsection{Tests for a second line component}\label{sec:res:narrow}

Diffuse gas would add lines at the velocity of the interstellar medium, narrower than those of the CVs. We tested for this by adding to the broad lines a second Fe\,XXV and Fe\,XXVI component with free velocity and line fluxes, in two versions: a narrow one ($\sigma_v\le50\,\kms$), for cool or recombining gas, and one of intermediate width ($80\le\sigma_v\le200\,\kms$), for hot gas, whose thermal width alone is $110\,\kms$ at 7\,keV. Each adds seven parameters.

In GC\_3 neither is required. The narrow component improves the fit by $\Delta C=1.8$ and would carry 7\% of the He$\alpha$ flux. The intermediate one improves it by $\Delta C=3.5$ (a chance probability of 0.84 for seven parameters if $\Delta C$ follows a $\chi^2$ distribution); at its best fit it has $\sigma_v=171\,\kms$, a velocity of $+18\,(-64,+111)\,\kms$, and 28\% of the He$\alpha$ flux. The Fe lines of GC\_3 are thus consistent with a single component four to five times broader than the stellar velocity dispersion ($75\,\kms$), but a contribution from hot gas of up to about 30\% of the He$\alpha$ flux is not excluded. If it were present, the remaining broad lines would be more redshifted ($+126$ and $+183\,\kms$ for Fe\,XXV and Fe\,XXVI, against $+81$ and $+143\,\kms$), so the redshift of the stellar lines does not depend on its absence.

A recombining plasma is not required in GC\_3 either. Adding one (\texttt{vrnei}, with its own velocity and width) to the broadband model of Section~\ref{sec:ana:model} lowers $C$ by 13 for six parameters, but the added plasma is not recombining: its temperature goes to the upper bound of 8\,keV and its ions are in equilibrium. It acts as a second hot component with narrow lines that takes 20--29\% of the 3--10\,keV flux, a share similar to that of the intermediate-width component above, and it drives the stellar lines to a width of $670\,\kms$. The recombination edges are not detected (Section~\ref{sec:res:diffuse}).

In the superbubble field the narrow component improves the fit by $\Delta C=15.2$ (a chance probability of 0.03). It lies at $-48\,(-96,+3)\,\kms$, consists almost entirely of the resonance line, and carries 11\% of the He$\alpha$ flux. A component with only the resonance line is not what a collisional plasma emits, so we regard it as marginal evidence that the lines of this field are not single Gaussians, not as a measurement of the hot gas there.

\subsection{Hard X-ray emission across the inner Galactic center}\label{sec:res:map}

\begin{figure}
\centering
\includegraphics[width=\columnwidth]{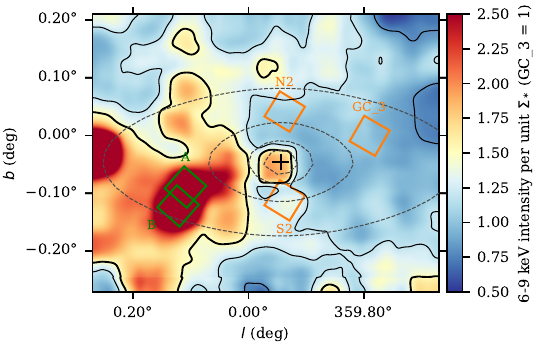}
\caption{Chandra 6--9\,keV intensity per unit stellar surface density, relative to GC\_3, over the area of Figure~\ref{fig:layout}a (point sources suppressed with a $1'$ median filter; X-ray and stellar-mass images smoothed with the same $3'$ boxcar; Section~\ref{sec:ana:map}). Solid contours: ratios of 0.8 and 1.2 (thin) and 1.5 (thick). Dashed contours: $\log\Sigma_*=4.75$, 5.0, 5.25, and 5.5 ($\Msun\,\mathrm{pc^{-2}}$) of the \citet{Hunter2024} model. Squares: the Resolve fields (orange) and the superbubble fields (green); cross: Sgr~A*.
\label{fig:ratio}}
\end{figure}

Figure~\ref{fig:ratio} shows the 6--9\,keV intensity per unit stellar mass. West of Sgr~A* and along the minor axis, the ratio stays between 0.8 and 1.2 over most of the area, out to the edge of the nuclear disk. There, the stellar emission calibrated in GC\_3 accounts for 91\% of the 6--9\,keV intensity remaining after the removal of point sources (93\% where $\Sigma_*>5.6\times10^4\,\Msun\,\mathrm{pc^{-2}}$). East of Sgr~A*, the ratio exceeds 1.5 over most of the nuclear disk and reaches 3--4 around the Arches and Quintuplet clusters, the superbubble, and the Radio Arc; the stars account for only 58\% of the intensity there (55\% where $\Sigma_*>5.6\times10^4\,\Msun\,\mathrm{pc^{-2}}$). Over the whole map the stellar share is 70\%. It is 60\% within $2'$ of Sgr~A*, which includes Sgr~A~East, and 83\% between $2'$ and $5'$. At the Resolve fields the map ratio is 1.07 (N2) and 1.37 (S2). About three quarters of the band is continuum, for which Resolve gives $1.26\pm0.12$ and $1.11\pm0.10$ (Section~\ref{sec:res:ratios}); the two instruments agree to within $\approx2\sigma$ in each field.

\section{Discussion}\label{sec:disc}

\subsection{The emissivity of the stars and its increase toward Sgr~A*}\label{sec:disc:emis}

At a projected distance of 23\,pc from Sgr~A*, the unresolved emission of GC\_3 has $L_{2-10}/M_*=$ \LtenA\,$\times10^{27}\,\mathrm{erg\,s^{-1}}\,\Msun^{-1}$, or 4\% more with the excluded sources. This is \Llocal\ times the combined 2--10\,keV emissivity of the ABs and CVs near the Sun, $(3.1\pm0.9)\times10^{27}\,\mathrm{erg\,s^{-1}}\,\Msun^{-1}$ \citep{Sazonov2006}, and comparable to the XMM-Newton profile of \citet{Heard2013} at this radius. The composition differs from the local one. Near the Sun the ABs emit about twice as much as the CVs in this band, $(2.0\pm0.8)$ against $(1.1\pm0.3)\times10^{27}\,\mathrm{erg\,s^{-1}}\,\Msun^{-1}$ \citep{Sazonov2006}, whereas our fit assigns $\approx0.9$ to the ABs and $\approx7.9$ to the CVs. The AB share is poorly constrained (\ABrange), so part of the hard emission may belong to hot ABs, but the CV emissivity per unit mass still exceeds the local value several times.
Part of the difference may come from the mass model, whose nuclear disk is 0.8 times as massive as in the model of \citet{Chatzopoulos2015} along this line of sight. The rest must come from the stars themselves, because the Resolve spectrum of GC\_3 requires no diffuse component: its Fe lines are broad, redshifted relative to the stars (Section~\ref{sec:disc:redshift}), and need no second component, and their ratios lie within the range of CVs. The CV Fe abundance, \FeA\ solar, is consistent with the suggestion of \citet{Anastasopoulou2023} that metal-rich stars account for much of the Fe\,XXV excess of the inner Galaxy, although our abundance is not independent of the temperature distribution and the reflection model (Appendix~\ref{app:tests}).

Three factors set the CV emissivity per unit stellar mass: the number of accreting WDs per unit mass, their mean accretion rate, and the energy released in the observed band per unit accreted mass. The last factor grows with the depth of the WD potential, and hence with the WD mass, and it is largest in intermediate polars, where most of the accretion energy emerges from the shock as hard X-rays \citep{Mukai2017}. More magnetic CVs with massive WDs have accordingly been proposed for the central parsecs \citep{Hailey2016,Mandel2026}. The Resolve spectrum of GC\_3 limits both effects at 23\,pc. If Fe\,I K$\alpha$ arises on the WD surfaces, its small redshift limits the mean WD mass to $\lesssim1.0\,\Msun$ at $2\sigma$ (Section~\ref{sec:disc:refl}), so the potential is at most 1.6 times deeper than for the $0.8\,\Msun$ typical of local CVs \citep{Zorotovic2011,Pala2022}. A population dominated by intermediate polars is disfavored by the Ly$\alpha$/He$\alpha$ ratio (Section~\ref{sec:disc:pop}). The Fe abundance raises the Fe\,XXV and Fe\,XXVI lines in proportion, which is consistent with their high equivalent widths, but it changes the bremsstrahlung continuum little and cannot explain the continuum emissivity. What remains is a larger number of accreting WDs per unit stellar mass, or higher accretion rates, than near the Sun. The CV emissivity is about seven times the local one in the adopted fit, and at least three times when the AB share, the mass model, and the local value are taken at the ends of their ranges. Whether this reflects the star-formation history of the nuclear disk, most of whose stars formed more than 8\,Gyr ago \citep{Nogueras-Lara2020,Schultheis2021}, or a difference in binary evolution in this dense, metal-rich environment remains open.

Closer to Sgr~A*, the Resolve spectra separate the stellar and diffuse contributions (Sections~\ref{sec:res:diffuse} and \ref{sec:res:ratios}). At projected distances of 10--13\,pc, the stellar spectrum of GC\_3, scaled by the stellar mass, and one 1\,keV plasma describe the spectra of N2 and S2. Once that plasma is subtracted, the Fe\,XXV, Fe\,XXVI, and Fe\,I K$\alpha$ fluxes per unit stellar mass equal those of GC\_3 within their errors of 15--30\%. The line emissivity of the stars therefore does not rise measurably between projected distances of 23 and 10--13\,pc. The Fe\,XXV excess of S2, 23\% per unit mass before the subtraction, is diffuse, and so is most of the emission below 4\,keV in both fields. The apparent increase of the emissivity toward Sgr~A* in these fields is thus not stellar.

The Chandra map places the Resolve fields in a wider context (Section~\ref{sec:res:map}). West of Sgr~A*, the stellar emission calibrated in GC\_3 accounts for more than 90\% of the hard emission, with the normalization of the mass model unchanged, so the emissivity per unit mass of the old population is uniform there to $\pm20\%$ over projected radii of 10--40\,pc. The excess lies east of Sgr~A*, where the recent star formation and its feedback are concentrated: the Arches and Quintuplet clusters, the superbubble, the Radio Arc, and Sgr~A~East, together with the X-ray reflection nebulae of the molecular clouds \citep{Ponti2015,Churazov2017}. The east--west asymmetry is hard to reconcile with an excess from the old stars, whose mass model is nearly symmetric about the minor axis, or with a uniform error in that model. It points instead to hot gas heated by young massive stars and supernovae, and to reflected emission, and it is consistent with the Fe\,XXV excess that remains near the center after the stellar contribution is removed \citep{Anastasopoulou2023}. The diffuse plasma of N2 and S2 is of a different kind, cooler and on the minor axis (Section~\ref{sec:disc:diffuse}).

These results suggest that the rise of the X-ray emissivity per unit stellar mass toward Sgr~A* has two parts. On scales of tens of parsecs, the elevated emissivity of the nuclear disk is stellar. A high Fe abundance strengthens its Fe lines, and its continuum requires more accreting WDs per unit stellar mass, or higher accretion rates, than near the Sun; a mean WD mass above $\approx1\,\Msun$ and a population dominated by intermediate polars are disfavored. The additional emission is diffuse: hot gas and reflection east of Sgr~A*, and a 1\,keV plasma seen within $\sim5'$ (10--15\,pc in projection) of it, which appears in the soft band and in the low-energy side of the Fe\,XXV complex. The steeper rise within $\sim2'$ (5\,pc in projection), where the NuSTAR hard emission and the dense source population reside \citep{Perez2015,Hailey2016,Zhu2018}, is not sampled by our fields. Two caveats apply: the comparison between fields depends on the relative masses of the nuclear cluster and disk in the mass model, and the fluxes are not corrected for possible differences in foreground absorption between the fields. Resolve fields at several radii and on both sides of Sgr~A* would turn this comparison into a profile of the stellar and diffuse emissivities.

\subsection{The diffuse plasma near Sgr~A*}\label{sec:disc:diffuse}

The diffuse plasma has the same temperature, 1.0\,keV, north and south of Sgr~A*, and nearly three times the emission measure in the south. For gas spread over the $3'$ circle and a depth of 20\,pc, the emission measures correspond to electron densities of 0.8 (N2) and 1.3\,$\mathrm{cm^{-3}}$ (S2), thermal pressures of $P/k\approx2$ and $3\times10^{7}\,\mathrm{K\,cm^{-3}}$, and, in S2, a thermal energy of $\approx6\times10^{50}$\,erg. The densities and pressures scale with the depth $d$ as $d^{-1/2}$ and the energy as $d^{1/2}$. The temperature is that of the soft component of the diffuse emission of the central region at CCD resolution \citep{Muno2004,Ponti2015}, and the fields lie on the minor axis, along which gas flows out of the central parsecs \citep{Nakashima2013,Ponti2019}. In S2 about a fifth of the soft counts assigned to this plasma is light that the mirror scatters from the brighter region closer to Sgr~A* (Section~\ref{sec:data:arf}); the emission measure is corrected for it on the assumption that the scattered light has the same spectrum.

The ionization state constrains the history of this gas. The plasma is in or near collisional equilibrium, with $\tau\gtrsim10^{12}\,\mathrm{cm^{-3}\,s}$ (Section~\ref{sec:res:diffuse}). At the density of S2 this takes $\approx2\times10^{4}$\,yr, which is also the time for gas to travel 10\,pc, the projected distance of S2 from Sgr~A* and so the least it can be, at the sound speed of a 1\,keV plasma, $520\,\kms$. An outflow driven by the massive stars of the central cluster and their supernovae would thus arrive at S2 close to equilibrium, and slightly over-ionized if it cools by expansion on the way, which is what the recombining fit of S2 suggests at low significance. The line width of the S2 plasma, $\sigma_v\approx120\,\kms$ against a thermal width of $40\,\kms$ for Fe, and its velocity, consistent with zero, indicate subsonic internal motions.

The same data argue against gas photoionized by an outburst of Sgr~A* about a century ago, the epoch indicated by the X-ray echoes in the molecular clouds \citep{Ponti2015,Churazov2017}, as the source of this emission. To reach $\tau\gtrsim10^{12}\,\mathrm{cm^{-3}\,s}$ in 100\,yr the gas would need $n_e\gtrsim300\,\mathrm{cm^{-3}}$. With the measured emission measure it would fill $\sim10^{-5}$ of the volume, at two hundred times the pressure estimated above. The recombination edges of Fe that cold, photoionized gas would emit are not detected, and the relic model disfavors an outburst of $10^{41}\,\mathrm{erg\,s^{-1}}$ or more a century ago. That luminosity refers to gas at the distance of Sgr~A~East from Sgr~A*; at the distances of our fields, 10--13\,pc or more, the same ionization requires a luminosity larger by the square of the ratio of the distances. An outburst of $10^{39}$--$10^{40}\,\mathrm{erg\,s^{-1}}$, the range inferred from the echoes, would leave no measurable imprint on the Fe lines at this distance, and our data do not constrain it.

The abundances raise a question that these data do not settle. The elements from Si to Ca have 0.3--0.4 of their solar abundances, and Fe about twice its solar value. The low values would follow if the 2--5\,keV continuum had another source, which dilutes the lines. A power law is not required, but the soft stellar emission is a candidate: the AB share of the stellar template is poorly constrained in GC\_3 (\ABrange), and the absorbing column of the stars in N2 and S2 is fitted together with the diffuse plasma. Spectra below 2\,keV, which the closed gate valve of Resolve blocks, would separate these terms.

\subsection{The CV population}\label{sec:disc:pop}

The Fe\,K line ratios place the population between the classes studied by \citet{Xu2016}. The Ly$\alpha$/He$\alpha$ ratio of 0.41 lies between those of polars (0.44) and dwarf novae (0.27) and well below that of intermediate polars (0.71). A mixture of magnetic and non-magnetic CVs, with relatively few intermediate polars, is therefore needed, as for the Galactic ridge \citep{Xu2016}. The Fe\,XXV equivalent width of $\approx670$\,eV, however, exceeds the class means of polars (221\,eV) and dwarf novae (438\,eV), and that of the Galactic ridge (490\,eV; \citealt{Xu2016}). These authors measure equivalent widths against the fitted continuum, as we do.
The high equivalent width is consistent with the Fe abundance of \FeA\ solar in the broadband fit. A higher abundance raises the Fe\,XXV and Fe\,XXVI lines relative to the continuum by the same factor and leaves their ratio and their velocities unchanged. Its effect can therefore be separated from those of the WD mass and of the magnetic fraction, which change the ionization balance (Ly$\alpha$/He$\alpha$) and the line shifts (Section~\ref{sec:disc:redshift}).

The high $G$ ratio ($1.30\pm0.24$, against 0.7--0.8 for a collisional plasma at these temperatures) needs an explanation. Resonance scattering by hot interstellar gas is not enough. Raising $G$ from 0.7 to 1.3 requires an optical depth of 0.4--0.8 in the $w$ line, or a column of (4--10)$\times10^{21}\,\mathrm{cm^{-2}}$ of gas hotter than $\sim$4\,keV, whereas a 7\,keV plasma with $n_e=0.1$--$0.4\,\mathrm{cm^{-3}}$ over 100--300\,pc gives only $3\times10^{19}$--$4\times10^{20}\,\mathrm{cm^{-2}}$. Resonance scattering inside the accretion columns of magnetic CVs is more plausible. It beams the resonance photons along the column \citep{Terada2004}, and Resolve observations of the polar AM~Her show resonance lines 30--35\% stronger when the accretion region faces the observer \citep{Terada2026}; photons scattered toward the WD are lost, which raises the average $G$ of a population. A contribution from photoionized gas is also possible: Chandra grating spectra show that some CVs, mostly intermediate polars, have line spectra driven by photoionization rather than by cooling \citep{Mukai2003}. Values of $G$ for the Fe\,XXV complex of individual CVs are only now becoming available with Resolve. In the intermediate polar EX~Hya a cooling-flow model overpredicts the resonance lines relative to the intercombination and forbidden lines, for which resonance scattering is a plausible explanation \citep{Ohshiro2026}.
A comparison sample is needed to test these explanations.

The Fe\,I K$\alpha$ line adds a further diagnostic. Fluorescence is excited only by photons above the Fe\,K edge at 7.11\,keV, so the strength of Fe\,I K$\alpha$ relative to Fe\,XXV and Fe\,XXVI measures how much of the emission comes from gas hot enough to radiate above the edge. In magnetic CVs that gas is set by the shock temperature, $kT_s\propto GM/R$, and hence by the WD mass. In GC\_3, Fe\,I K$\alpha$ has $\approx0.19$ times the flux of Fe\,XXV He$\alpha$ and $\approx0.45$ times that of Fe\,XXVI Ly$\alpha$ (Table~\ref{tab:lines}). Among the classes of \citet{Xu2016}, the ratio of the Fe\,K$\alpha$ and He$\alpha$ equivalent widths rises with Ly$\alpha$/He$\alpha$: 0.14 for dwarf novae, 0.30 for polars, and 1.07 for intermediate polars. GC\_3 falls near the polars and dwarf novae, in agreement with its ionization ratio. Turning these ratios into a WD mass would require the reflection geometry and the Fe abundance, which Resolve spectra of CVs of known mass can calibrate.

\subsection{The origin of the redshift}\label{sec:disc:redshift}

Two effects shift the Fe lines of accreting WDs to the red.

\textit{Gravitational redshift.} Photons emitted near the WD surface are redshifted by $GM/(Rc)$: 31, 51, 81, and 138\,$\kms$ for $M=0.6$, 0.8, 1.0, and 1.2\,$\Msun$ with the mass--radius relation of \citet{Nauenberg1972}. This applies to all CV classes but is reduced for emission far above the surface.

\textit{Settling flow.} In magnetic CVs the gas falls along the field lines at nearly the free-fall velocity $v_{\rm ff}=(2GM/R)^{1/2}$, is stopped in a strong shock, and then settles onto the WD while it cools. Its velocity below the shock follows from the conservation of mass and momentum in a column of constant cross section, neglecting gravity over the short column height. The mass flux $j=\rho v$ is constant, and the momentum flux $P+\rho v^2$ equals the ram pressure of the infalling gas, $j\,v_{\rm ff}$, because the infalling gas is cold. Hence $P=j\,(v_{\rm ff}-v)$. With $P=\rho kT/(\mu m_{\rm H})=j\,kT/(\mu m_{\rm H}v)$, this gives
\begin{equation}
v\,(v_{\rm ff}-v)=\frac{kT}{\mu m_{\rm H}} . \label{eq:settle}
\end{equation}
Just below the shock, $v=v_{\rm ff}/4$ and $kT_s=\frac{3}{16}\mu m_{\rm H}v_{\rm ff}^2$, the strong-shock jump conditions for $\gamma=5/3$, which satisfy Equation~(\ref{eq:settle}). Deeper in the column, where $v\ll v_{\rm ff}$, $v\approx kT/(\mu m_{\rm H}v_{\rm ff})=\frac{3}{16}\,v_{\rm ff}\,(T/T_s)$: gas at a given temperature moves more slowly onto a more massive WD. The shock is hotter on a heavier WD ($kT_s\approx22$\,keV for $0.6\,\Msun$ and $\approx100$\,keV for $1.2\,\Msun$, with $\mu=0.615$), while the temperature at which a given ion emits is fixed by atomic physics, so the gas that emits Fe\,XXVI has cooled to a smaller fraction of $T_s$. At the nearly constant pressure of the column, $P\approx j\,v_{\rm ff}$, it is then denser and, because the mass flux is conserved, slower. The gravitational redshift, in contrast, rises steeply with mass, because a heavier WD is also smaller. The accretion region is seen only when it faces the observer, so the gas always moves away from us; averaged over orientations, the projected velocity is about half of $v$. We take temperatures of 7.5\,keV for Fe\,XXV He$\alpha$ and 13\,keV for Fe\,XXVI Ly$\alpha$. In collisional equilibrium the line emissivities peak at 4.9 and 11\,keV (APEC), and in an isobaric cooling column with a shock temperature of 20--40\,keV the emission-weighted mean temperatures are 7.3--8.5 and 12--18\,keV. The projected velocities from Equation~(\ref{eq:settle}) are then 146 and 270\,$\kms$ for a 0.6\,$\Msun$ WD and 65 and 114\,$\kms$ for 1.2\,$\Msun$.
 These are upper limits: each ion forms over a range of temperatures, part of the far pole's flow is visible when the shock stands high, and non-magnetic CVs, whose boundary layers rotate rather than fall, add no net shift.

\begin{figure}
\centering
\includegraphics[width=\columnwidth]{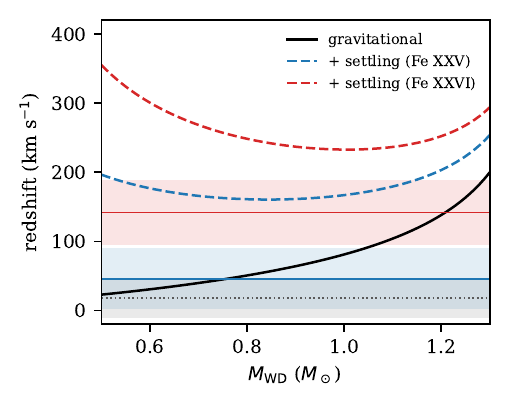}
\caption{Redshift of the Fe lines of accreting WDs as a function of WD mass. Black: gravitational redshift at the surface. Dashed: gravitational redshift plus the projected settling velocity (Equation~\ref{eq:settle}) for temperatures of 7.5\,keV (Fe\,XXV, blue) and 13\,keV (Fe\,XXVI, red); these are upper limits for a mixed population. Horizontal lines and bands: mean offsets of GC\_3 and N2 with $1\sigma$ statistical ranges for Fe\,XXV (blue), Fe\,XXVI (red), and Fe\,I K$\alpha$ (gray, dotted), which measures the gravitational term alone if it arises on the WD surface (Section~\ref{sec:disc:refl}).
\label{fig:model}}
\end{figure}

Figure~\ref{fig:model} compares these expectations with the measured offsets. Fe\,XXVI, at \XXVIpair\,$\kms$, would require $M\gtrsim1.2\,\Msun$ if its shift were purely gravitational, and $M\gtrsim1.05\,\Msun$ even at its $1\sigma$ lower bound. Fe\,XXV (\XXVpair\,$\kms$) and Fe\,I (\FeIpair\,$\kms$) are consistent with the gravitational redshift of WDs of 0.6--0.8\,$\Msun$, typical of CVs \citep{Zorotovic2011,Pala2022}. Fe\,XXVI exceeds Fe\,I by $+124\pm55\,\kms$ and Fe\,XXV by $+96\pm64\,\kms$, the sign expected from settling flows, which shift the hotter ion more. The XRISM spectrum of the polar AM~Her shows the same ordering, with mean velocities of $144\pm6$ and $226\pm8\,\kms$ for Fe\,XXV and Fe\,XXVI \citep[not corrected for the systemic velocity;][]{Terada2026}. The intermediate polar EX~Hya does not: its effective mean velocities are $60\pm8$ (Fe\,XXV $x$, $y$, $z$), $24\pm9$ (Fe\,XXV $w$), and $33\pm12\,\kms$ (Fe\,XXVI), again without correction for the systemic velocity \citep{Ohshiro2026}. A population average therefore depends on the mix of CV classes.
Our differences are significant at $\le2.1\sigma$, so the data are consistent with settling flows but do not yet require them. The gravitational and settling terms depend on the WD mass in opposite directions, so the mean shift alone constrains the mass only weakly, whereas the difference between the ions measures the settling velocity, which depends on $v_{\rm ff}$ and on the share of magnetic CVs. Converting it into a mass or a magnetic fraction requires models of the post-shock column that include occultation and radiative transfer \citep{Hayashi2014}, calibrated with Resolve spectra of magnetic CVs of known mass \citep{Ohshiro2026}.

The widths of the lines ($\sigma_v\approx250$--$340\,\kms$ in GC\_3 after correction for the bias of the line model) are several times the stellar velocity dispersion and comparable to the orbital and flow velocities in CVs, which supports this interpretation.

\subsection{The origin of the Fe\,I K$\alpha$ line}\label{sec:disc:refl}

The Fe\,I K$\alpha$ line of GC\_3 has an equivalent width of $\approx115$\,eV. This is above the class means for polars ($67\pm44$\,eV) and dwarf novae ($62\pm19$\,eV) and equal to those for intermediate polars ($115\pm9$\,eV) and the Galactic ridge \citep[110\,eV;][]{Xu2016}.
Relative to the Fe\,XXV line, however, the Fe\,I line is no stronger than in polars and dwarf novae (Section~\ref{sec:disc:pop}), so a population with a high Fe abundance can produce it, and reflection by molecular gas is not required in this field, although the equivalent width alone does not exclude a contribution. In CVs, about half of the X-rays from the post-shock plasma are intercepted by the WD surface, and further fluorescence arises in the accretion column of magnetic CVs or the accretion disk of non-magnetic ones \citep{Ezuka1999,Xu2016}. The line flux per unit stellar mass is the same in N2 and S2 as in GC\_3 (Table~\ref{tab:lines}), again as expected if it follows the stars. In S2, however, the line is broad and its centroid is not constrained, so part of it may have another origin there.

Reflection also produces a continuum, a Compton-scattered hump above $\sim$10\,keV whose strength is described by the reflection fraction $R=\Omega/2\pi$, with $\Omega$ the solid angle of the reflector seen from the X-ray source. The data do not require it (Appendix~\ref{app:tests}). When the continuum is computed from the CV spectrum itself, the fit prefers $R\approx3.4$, well above the $R\lesssim1$ that the WD surface can provide; the fit uses the hump to adjust the curvature of the continuum, which also depends on the absorption and the temperature distribution. A WD-surface continuum of the expected strength, a few percent of the 5--8\,keV flux, is allowed but not measured. The data likewise do not call for a hard continuum from unresolved nonthermal sources, such as background AGN or interactions of low-energy cosmic rays, although a contribution at a similar level cannot be excluded.

Two other sources could contribute to the line. In magnetic CVs the pre-shock accretion flow can add fluorescence to that of the WD surface \citep{Ezuka1999}. In V1223~Sgr a redshifted component modulated with the WD spin has been traced to this flow \citep{Hayashi2011}, and in AM~Her the fluorescent line is broad ($\sigma_v\approx420$--$500\,\kms$) with a mean velocity of only $26$--$36\,\kms$, which points to a contribution from the cold accretion flow \citep{Terada2026}. The line of GC\_3 is much narrower ($\approx100\,\kms$), so it is not dominated by such a flow. Symbiotic stars, in which a WD accretes from the wind of a red giant, are another possibility. Some have hard, heavily absorbed spectra from the inner accretion region \citep[$\delta$ type;][]{Luna2013}, and the dense wind can reprocess these X-rays into Fe\,K$\alpha$ emission with narrow lines. Symbiotic stars have strong Fe\,I lines \citep[mean equivalent width 280\,eV;][]{Xu2016} but are much rarer than CVs per unit stellar mass, and the brighter ones would be resolved by Chandra and excluded.

If the line photons are reflected at the WD surface, their centroid carries the full gravitational redshift of the surface but none of the settling flow, because the reflecting material is at rest on the star. The Fe\,I offset, \FeIpair\,$\kms$, would then measure $\langle GM/Rc\rangle$ directly. Its central value is below the redshift of a $0.6\,\Msun$ WD ($31\,\kms$) but consistent within $1\sigma$ with that of the mean mass of WDs in CVs, $\approx0.8\,\Msun$ \citep[$51\,\kms$;][]{Zorotovic2011,Pala2022}, and, including the systematic errors, it excludes a mean gravitational redshift above $\approx90\,\kms$ ($M\gtrsim1.0\,\Msun$) at $2\sigma$. The limit assumes neutral Fe. The K$\alpha$ centroid moves by several eV, in either direction, between Fe\,I and Fe\,XI and rises to 6.43\,keV by Fe\,XVII \citep{Kallman2004}; 1\,eV corresponds to $47\,\kms$, so the result holds only if the fluorescing gas is close to neutral.
 The excess of Fe\,XXVI over Fe\,I, $+124\pm55\,\kms$, then has the size of the projected settling velocity of the hotter gas for WDs of 0.6--1.0\,$\Msun$, diluted by the non-magnetic CVs. This interpretation assumes that the WD surface dominates the line, which its strength and narrow width ($\approx100\,\kms$, comparable to WD orbital velocities) support but do not prove. Fluorescence in the disks of non-magnetic CVs broadens the line without a net shift, fluorescence in the pre-shock flow produces a redshifted component, an unmodeled Compton shoulder pulls the centroid slightly to the red, and reflection by molecular gas would add emission at the velocity of that gas, which spans $\sim\pm100\,\kms$ in the Central Molecular Zone.

\subsection{Implications}\label{sec:disc:impl}

The stellar spectrum calibrated here, with its normalization tied to the stellar mass and its absorption described by a patchy foreground column, is the foreground that any study of hot gas in the Central Molecular Zone must remove. Because the stellar Fe\,XXVI line, and possibly Fe\,XXV, is redshifted by up to 100--150\,$\kms$ relative to the stars, a velocity measured for diffuse gas from the Fe\,K lines is biased unless the stellar contribution is modeled with its own kinematics. In the superbubble field, for example, the broad, redshifted stellar lines must be modeled before the lines of the hot gas can be measured.

The redshift also gives a way to measure the contribution of CVs to the apparently diffuse emission: hot gas in the nuclear disk shares the rotation of the stars and the gas, whereas the CV lines are offset from it. Deeper Resolve observations of several fields on both sides of Sgr~A* and at different latitudes would separate rotation from the intrinsic redshift, map the stellar and diffuse emissivities, and compare the WD populations of the nuclear cluster, the nuclear disk, and the bar. They would also test the explanation of the enhanced emissivity given in Section~\ref{sec:disc:emis}: the Fe\,I redshift measures the mean WD mass, the difference between the ions then gives the share of magnetic systems, and the equivalent widths give the Fe abundance. The statistical error of the difference between Fe\,XXVI and Fe\,I, $\pm61\,\kms$ in GC\_3, would reach its systematic error of $\pm22\,\kms$ in about 700--800\,ks at the count rate of GC\_3.

\section{Summary and conclusions}\label{sec:sum}

We analyzed XRISM Resolve spectra of three fields in the nuclear stellar disk together with 1.46\,Ms of Chandra ACIS-I data. We predicted the stellar mass along each line of sight with the \citet{Hunter2024} model and described the absorption of the stars with a patchy foreground column. The stellar spectrum calibrated in the field farthest from Sgr~A*, scaled by mass, served to isolate the diffuse emission of the two fields closer to it. Line velocities were measured with a line-by-line model whose bias we calibrated with simulations, and referred to the mean stellar velocity from dynamical models. Our main results are:

\begin{enumerate}
\item In GC\_3, $9.6'$ (23\,pc in projection) from Sgr~A*, the emission of sources fainter than $\approx6\times10^{32}\,\mathrm{erg\,s^{-1}}$ is described above 3\,keV by CVs and ABs to within the calibration uncertainties. The intrinsic emissivity is $L_{2-10}/M_*\approx$ \LtenA\ and $L_{5-8}/M_*\approx$ \LfiveA\ ($10^{27}\,\mathrm{erg\,s^{-1}}\,\Msun^{-1}$), about \Llocal\ times that of the sources near the Sun. The emission is stellar: its Fe lines are broad, redshifted, and need no second component.
\item The Fe\,K line ratios (Ly$\alpha$/He$\alpha=0.41\pm0.06$, Fe\,I K$\alpha$/He$\alpha\approx0.19$) indicate a mix of magnetic and non-magnetic CVs with few intermediate polars. The forbidden and intercombination lines of Fe\,XXV are enhanced relative to the resonance line ($G=1.30\pm0.24$), possibly by resonance scattering in the accretion columns.
\item At $4'$--$5'$ (10--13\,pc in projection) north and south of Sgr~A*, the spectra are described by the stellar emission of GC\_3, scaled by the stellar mass, plus a 1.0\,keV plasma with $n_e\sim1\,\mathrm{cm^{-3}}$. After this plasma is subtracted, the Fe\,XXV, Fe\,XXVI, and Fe\,I fluxes per unit stellar mass equal those of GC\_3 within 15--30\%, so the stellar emissivity does not rise measurably over this range; the 23\% excess of Fe\,XXV south of Sgr~A* is diffuse.
\item The diffuse plasma is in or near ionization equilibrium ($\tau\gtrsim10^{12}\,\mathrm{cm^{-3}\,s}$), which at its density takes about as long as an outflow from the central cluster needs to reach these fields. Strongly over-ionized gas, recombination edges of Fe, and the imprint of an outburst of Sgr~A* brighter than $\sim10^{41}\,\mathrm{erg\,s^{-1}}$ a century ago are not found.
\item With the GC\_3 calibration, the stars account for more than 90\% of the Chandra 6--9\,keV emission west of Sgr~A* but less than 60\% east of it, where recent star formation and its feedback are concentrated.
\item Relative to the stars, Fe\,XXVI is redshifted by \XXVIpair\,(stat) $\pm27$\,(sys)\,$\kms$ in GC\_3 and N2, a 2.6$\sigma$ result. The Fe\,XXV and Fe\,I K$\alpha$ shifts are smaller and consistent with the gravitational redshift of WDs of typical mass. If Fe\,I K$\alpha$ arises on the WD surfaces, its shift limits the mean gravitational redshift to $\lesssim90\,\kms$, or the mean WD mass to $\lesssim1.0\,\Msun$ ($2\sigma$), and the larger shift of Fe\,XXVI is consistent with settling flows in magnetic CVs.
\item These results constrain what raises the emissivity of the nuclear disk above the local one. The Fe abundance of \FeA\ solar strengthens the Fe lines but hardly changes the continuum. The limit on the mean WD mass and the line ratios disfavor heavier WDs and a population dominated by intermediate polars as the main cause. The continuum then requires more accreting WDs per unit stellar mass, or higher accretion rates, than near the Sun.
\end{enumerate}

Resolve can thus measure the kinematics and composition of an unresolved stellar population in X-rays. Deeper observations of fields across the nuclear disk can turn the redshifts of the Fe lines into a measurement of WD masses, and the line fluxes into maps of the stellar and diffuse emissivities of the Galactic nucleus.

\begin{acknowledgments}
We thank the XRISM Galactic center team for discussions. Q.D.W. acknowledges support from NASA through grant 80NSSC23K0738. This research used data and software provided by the High Energy Astrophysics Science Archive Research Center (HEASARC) at NASA's Goddard Space Flight Center, and data obtained from the Chandra Data Archive and software provided by the Chandra X-ray Center (CXC) in the application package CIAO.
\end{acknowledgments}

\facilities{XRISM (Resolve), CXO (ACIS)}
\software{HEASoft, XSPEC \citep{Arnaud1996}, CIAO \citep{Fruscione2006}, AGAMA \citep{Vasiliev2019}, Astropy, SciPy, Matplotlib}

\appendix

\section{The observed fraction of the Chandra extraction region}\label{app:cov}

The Chandra spectrum of GC\_3 combines 35 observations, most of which cover only part of the $3'$ circle. The response that \texttt{specextract} computes for each observation is an average over the observed part of the region, weighted by exposure and including mirror vignetting. Folding a model of the full circle through the combined response would therefore overpredict the counts by $1/q$, where
\begin{equation}
q=\frac{\sum_i t_i\int_{R}m_i\,d\Omega}{\Omega_{3'}\sum_i t_i} . \label{eq:q}
\end{equation}
Here $t_i$ is the exposure of observation $i$, $m_i$ its exposure mask, $R$ the extraction region (the $3'$ circle minus the five excluded sources), and $\Omega_{3'}$ the solid angle of the full circle. The masks are exposure maps of an idealized detector: \texttt{mkinstmap} is run with unit quantum efficiency, unit mirror area (no vignetting), and no dead-area correction, but with the bad pixels and columns of the observation excluded, and \texttt{mkexpmap} then normalizes the dither-averaged map by the exposure time. Each sky pixel thus gets the fraction of the exposure during which it fell on a good detector pixel: 1 inside the chips, 0 in the gaps and outside the array, and intermediate values in the strips along the chip edges and gaps that the dither sweeps across and along the bad columns. The quantum efficiency and vignetting are in the response, so they are not counted twice.

Equation~(\ref{eq:q}) gives $q=0.530$ for the full circle and $q=0.505$ for the extraction region; the excluded sources remove 4.4\% of the circle. An earlier estimate from the outlines of the I-array chips (CCDs 0--3) in the field-of-view files gave 0.599 for the full circle and 0.571 for the extraction region. That estimate treats every pixel inside a chip outline as fully exposed and ignores the chip gaps and the dithered edges, which matter for GC\_3 because the array edge cuts the circle in most observations. The mask-based value is 12\% lower. When the Chandra normalization is left free in the joint fit, it converges to $0.554\pm0.010$ for the adopted model (0.529--0.554 for the alternatives of Table~\ref{tab:tests}), between the mask and outline values and 5--10\% above the mask value. Fixing it at the area fraction, 0.505, raises $C$ by 23 and leaves the Resolve spectrum 10\% below the model at 3--6\,keV. About half of this difference is geometric. $q$ is an area fraction, but Chandra covers mainly the side of the circle nearer Sgr~A*, where the stellar surface density is higher ($\Sigma_*$ varies from 5.9 to $10.4\times10^4\,\Msun\,\mathrm{pc^{-2}}$ across the circle). Weighting the masks in Equation~(\ref{eq:q}) by $\Sigma_*$ gives 0.533, 5.6\% above the area fraction. Fixing the normalization at 0.533 raises $C$ by only 4.4, with $L_{5-8}/M_*=3.1$ (Table~\ref{tab:tests}). The fitted factor exceeds 0.533 by $4\pm2\%$, which measures the relative normalization of the two instruments for this diffuse emission. No comparison between Resolve and ACIS for extended emission has been published. For point sources, coordinated campaigns find Resolve fluxes within $\approx5\%$ of NuSTAR and Xtend at 2--10\,keV, with Chandra (HETG) and XMM-Newton giving lower fluxes than XRISM \citep{XrismCollaboration2025,Madsen2026}. Our offset has the opposite sign (Chandra higher) but is small. Possible contributors are the Resolve effective area for extended emission with the gate valve closed, which was calibrated on the ground only above 2.6\,keV \citep{XrismCollaboration2025}, the time-dependent contamination of the ACIS filters over the 24 years spanned by the Chandra data, and the use of one exposure-weighted response for observations whose coverage and responses differ.
We therefore leave the Chandra normalization free in the adopted model and use the coverage from the masks as a check. Table~\ref{tab:tests} lists fits with the normalization fixed at both values; those at the area fraction overstate the cost of fixing it.

\section{Tests of the broadband model}\label{app:tests}

Table~\ref{tab:tests} lists the fits used to test the broadband model and to estimate its systematic uncertainties. All use the same components as the adopted model except where noted.

\textit{Chandra particle background.} Scaling the stowed background by 0.94 lowers $C$ by 8--22 relative to the nominal scaling, depending on the other settings.
The best value is close to the 0.97 at which the background matches the 9--12\,keV counts. With a reflection continuum and the normalization fixed, the minimum lies at 0.97 and a scale of 0.9 is clearly worse. The parameters do not vary smoothly along this sequence (Table~\ref{tab:tests}), which shows that the likelihood has several minima of similar depth.

\textit{Chandra normalization.} Fixing the normalization at the $\Sigma_*$-weighted coverage, 0.533 (Appendix~\ref{app:cov}), raises $C$ by 4, with little change in the spectral parameters. Fixing it at the area fraction, 0.505, raises $C$ by 20--25 and leaves Resolve 10\% low at 3--6\,keV.

\textit{Reflection continuum.} Adding a Compton-reflection continuum (CREFL16) to the Fe\,I lines does not improve the fit consistently ($C$ changes by $-5$ to $+12$ among the pairs of fits in Table~\ref{tab:tests}). If the continuum is computed from the CV spectrum itself, the fit prefers a reflection fraction of 3.4, far above the $\lesssim1$ that the WD surfaces can provide. In these fits the reflection continuum absorbs part of the 5--8\,keV flux, which is why their $L_{5-8}/M_*$ of the CVs and ABs alone is lower.

\textit{AB share and CV temperature distribution.} These are degenerate with each other and with the soft plasma: in some fits the AB component merges with the soft plasma ($kT\approx0.6$\,keV) and its share of the 2--10\,keV flux drops to zero, while the CV dispersion moves between its lower bound and 0.4\,dex. $L_{5-8}/M_*$ is much less affected.

\textit{Chandra above 6\,keV.} Because the Chandra particle background dominates above 6\,keV, we also fitted with the Chandra spectrum limited to 1.5--6\,keV, keeping the CV and AB spectral shapes at the adopted values (with the shapes free, the fit did not converge). The Chandra normalization becomes 0.531 and $L_{5-8}/M_*$ decreases by 7\%, to 2.8; above 6\,keV only Resolve then constrains the spectrum.

\begin{deluxetable*}{lcccccc}
\tablecaption{Alternative broadband fits of GC\_3\label{tab:tests}}
\tablehead{\colhead{Fit} & \colhead{$C$/dof} & \colhead{$N_{\rm fg}$} & \colhead{$T_{\rm mean}$} & \colhead{Fe} & \colhead{AB share} & \colhead{$L_{2-10}/M_*$, $L_{5-8}/M_*$}}
\startdata
\multicolumn{7}{l}{Fe\,I lines without a reflection continuum:} \\
\quad Adopted ($f_{\rm NXB}=0.94$, normalization free: 0.554) & 2648.6/2133 & 16.0 & 8.6 & 1.49 & 0.10 & 8.8, 3.0 \\
\quad $f_{\rm NXB}=0.94$, normalization 0.533 & 2653.0/2134 & 16.1 & 8.3 & 1.44 & 0.10 & 9.1, 3.1 \\
\quad $f_{\rm NXB}=0.97$, normalization 0.533 & 2655.8/2134 & 17.2 & 8.9 & 1.41 & 0.17 & 9.4, 3.1 \\
\quad $f_{\rm NXB}=1$, normalization 0.533 & 2674.8/2134 & 15.7 & 8.7 & 1.49 & 0.16 & 9.0, 3.0 \\
\quad $f_{\rm NXB}=0.94$, normalization 0.505 & 2671.5/2134 & 20.5 & 8.1 & 1.08 & 0.19 & 10.9, 3.6 \\
\quad $f_{\rm NXB}=0.97$, normalization 0.505 & 2677.2/2134 & 14.4 & 7.3 & 1.27 & 0.01 & 8.8, 3.1 \\
\quad $f_{\rm NXB}=1$, normalization 0.505 & 2679.7/2134 & 19.7 & 8.3 & 1.11 & 0.26 & 10.7, 3.4 \\
\quad Chandra $<6$\,keV, shapes fixed (normalization 0.531) & 2387.0/1996 & 14.1 & (8.6) & (1.49) & 0.12 & 8.5, 2.8 \\
\multicolumn{7}{l}{With a reflection continuum (CREFL16):} \\
\quad $f_{\rm NXB}=0.94$, normalization free (0.551) & 2655.3/2133 & 11.9 & 7.8 & 1.73 & 0.01 & 6.5, 2.3 \\
\quad $f_{\rm NXB}=1$, normalization free (0.529) & 2677.5/2133 & 15.0 & 8.2 & 1.42 & 0.26 & 7.7, 2.4 \\
\quad $f_{\rm NXB}=0.94$, normalization 0.505 & 2675.9/2134 & 13.6 & 8.8 & 1.78 & 0.17 & 7.7, 2.6 \\
\quad $f_{\rm NXB}=0.97$, normalization 0.505 & 2672.5/2134 & 15.3 & 8.1 & 1.39 & 0.24 & 8.2, 2.6 \\
\quad $f_{\rm NXB}=1$, normalization 0.505 & 2691.3/2134 & 18.2 & 8.1 & 1.38 & 0.40 & 10.3, 2.7 \\
\quad $f_{\rm NXB}=0.9$, normalization 0.505 & 2705.0/2134 & 12.3 & 7.8 & 1.70 & 0.00 & 7.2, 2.6 \\
\enddata
\tablecomments{Best fits; the adopted fit and the first fit at 0.505 were refitted with error estimation, which moved them slightly from the grid values. Normalizations of 0.533 and 0.505 are the $\Sigma_*$-weighted coverage and the area fraction of Appendix~\ref{app:cov}. $N_{\rm fg}$ in $10^{22}\,\mathrm{cm^{-2}}$; $T_{\rm mean}$ in keV; Fe relative to solar \citep{Lodders2009}; AB share of the intrinsic 2--10\,keV stellar flux; $L/M_*$ in $10^{27}\,\mathrm{erg\,s^{-1}}\,\Msun^{-1}$ for the CV and AB components (in the fits with a reflection continuum, without that continuum).}
\end{deluxetable*}

\bibliography{refs_cv}{}

\begin{thebibliography}{}
\expandafter\ifx\csname natexlab\endcsname\relax\def\natexlab#1{#1}\fi
\providecommand{\url}[1]{\href{#1}{#1}}
\providecommand{\dodoi}[1]{doi:~\href{http://doi.org/#1}{\nolinkurl{#1}}}
\providecommand{\doeprint}[1]{\href{http://ascl.net/#1}{\nolinkurl{http://ascl.net/#1}}}
\providecommand{\doarXiv}[1]{\href{https://arxiv.org/abs/#1}{\nolinkurl{https://arxiv.org/abs/#1}}}

\bibitem[{K. {Anastasopoulou} {et~al.}(2023){Anastasopoulou}, {Ponti},
  {Sormani}, {Locatelli}, {Haberl}, {Morris}, {Churazov}, {Sch{\"o}del},
  {Maitra}, {Campana}, \& et~al.}]{Anastasopoulou2023}
{Anastasopoulou}, K., {Ponti}, G., {Sormani}, M.~C., {et~al.} 2023,
  \bibinfo{title}{{Study of the excess Fe XXV line emission in the central
  degrees of the Galactic centre using XMM-Newton data},} \aap, 671, A55,
  \dodoi{10.1051/0004-6361/202245001}

\bibitem[{K.~A. {Arnaud}(1996){Arnaud}}]{Arnaud1996}
{Arnaud}, K.~A. 1996, \bibinfo{title}{{XSPEC: The First Ten Years},} in
  Astronomical Society of the Pacific Conference Series, Vol. 101, Astronomical
  Data Analysis Software and Systems V, ed. G.~H. {Jacoby} \& J.~{Barnes}, 17

\bibitem[{W. {Cash}(1979){Cash}}]{Cash1979}
{Cash}, W. 1979, \bibinfo{title}{{Parameter estimation in astronomy through
  application of the likelihood ratio.},} \apj, 228, 939,
  \dodoi{10.1086/156922}

\bibitem[{S. {Chatzopoulos} {et~al.}(2015){Chatzopoulos}, {Fritz}, {Gerhard},
  {Gillessen}, {Wegg}, {Genzel}, \& {Pfuhl}}]{Chatzopoulos2015}
{Chatzopoulos}, S., {Fritz}, T.~K., {Gerhard}, O., {et~al.} 2015,
  \bibinfo{title}{{The old nuclear star cluster in the Milky Way: dynamics,
  mass, statistical parallax, and black hole mass},} \mnras, 447, 948,
  \dodoi{10.1093/mnras/stu2452}

\bibitem[{Y. {Cheng} {et~al.}(2021){Cheng}, {Wang}, \& {Lim}}]{Cheng2021}
{Cheng}, Y., {Wang}, Q.~D., \& {Lim}, S. 2021, \bibinfo{title}{{X-ray
  spectroscopy of the starburst feedback in 30 Doradus},} \mnras, 504, 1627,
  \dodoi{10.1093/mnras/stab1040}

\bibitem[{E. {Churazov} {et~al.}(2017){Churazov}, {Khabibullin}, {Ponti}, \&
  {Sunyaev}}]{Churazov2017}
{Churazov}, E., {Khabibullin}, I., {Ponti}, G., \& {Sunyaev}, R. 2017,
  \bibinfo{title}{{Polarization and long-term variability of Sgr A* X-ray
  echo},} \mnras, 468, 165, \dodoi{10.1093/mnras/stx443}

\bibitem[{M.~E. {Eckart} {et~al.}(2024){Eckart}, {Brown}, {Chiao},
  {et~al.}}]{Eckart2024}
{Eckart}, M.~E., {Brown}, G.~V., {Chiao}, M.~P., {et~al.} 2024,
  \bibinfo{title}{{Energy gain scale calibration of the XRISM Resolve
  microcalorimeter spectrometer: ground calibration results and on-orbit
  comparison},} in Proc. SPIE, Vol. 13093, Space Telescopes and Instrumentation
  2024: Ultraviolet to Gamma Ray, \dodoi{10.1117/12.3019276}

\bibitem[{H. {Ezuka} {\&} M. {Ishida}(1999){Ezuka} \& {Ishida}}]{Ezuka1999}
{Ezuka}, H., \& {Ishida}, M. 1999, \bibinfo{title}{{Iron Line Diagnostics of
  the Postshock Hot Plasma in MagneticCataclysmic Variables Observed with
  ASCA},} \apjs, 120, 277, \dodoi{10.1086/313181}

\bibitem[{A.~R. {Foster} {et~al.}(2012){Foster}, {Ji}, {Smith}, \&
  {Brickhouse}}]{Foster2012}
{Foster}, A.~R., {Ji}, L., {Smith}, R.~K., \& {Brickhouse}, N.~S. 2012,
  \bibinfo{title}{{Updated Atomic Data and Calculations for X-Ray
  Spectroscopy},} \apj, 756, 128, \dodoi{10.1088/0004-637X/756/2/128}

\bibitem[{A. {Fruscione} {et~al.}(2006){Fruscione}, {McDowell}, {Allen},
  {Brickhouse}, {Burke}, {Davis}, {Durham}, {Elvis}, {Galle}, {Harris}, \&
  et~al.}]{Fruscione2006}
{Fruscione}, A., {McDowell}, J.~C., {Allen}, G.~E., {et~al.} 2006,
  \bibinfo{title}{{CIAO: Chandra's data analysis system},} in Society of
  Photo-Optical Instrumentation Engineers (SPIE) Conference Series, Vol. 6270,
  Observatory Operations: Strategies, Processes, and Systems, ed. D.~R. {Silva}
  \& R.~E. {Doxsey}, 62701V, \dodoi{10.1117/12.671760}

\bibitem[{{}{GRAVITY Collaboration} {et~al.}(2019){GRAVITY Collaboration},
  {Abuter}, {Amorim}, {Baub{\"o}ck}, {Berger}, {Bonnet}, {Brandner},
  {Cl{\'e}net}, {Coud{\'e} Du Foresto}, {de Zeeuw}, \&
  et~al.}]{GRAVITYCollaboration2019}
{GRAVITY Collaboration}, {Abuter}, R., {Amorim}, A., {et~al.} 2019,
  \bibinfo{title}{{A geometric distance measurement to the Galactic center
  black hole with 0.3\% uncertainty},} \aap, 625, L10,
  \dodoi{10.1051/0004-6361/201935656}

\bibitem[{C.~J. {Hailey} {et~al.}(2016){Hailey}, {Mori}, {Perez}, {Canipe},
  {Hong}, {Tomsick}, {Boggs}, {Christensen}, {Craig}, {Fornasini}, \&
  et~al.}]{Hailey2016}
{Hailey}, C.~J., {Mori}, K., {Perez}, K., {et~al.} 2016,
  \bibinfo{title}{{Evidence for Intermediate Polars as the Origin of the
  Galactic Center Hard X-ray Emission},} \apj, 826, 160,
  \dodoi{10.3847/0004-637X/826/2/160}

\bibitem[{T. {Hayashi} {\&} M. {Ishida}(2014){Hayashi} \&
  {Ishida}}]{Hayashi2014}
{Hayashi}, T., \& {Ishida}, M. 2014, \bibinfo{title}{{A new comprehensive X-ray
  spectral model from the post-shock accretion column in intermediate polars},}
  \mnras, 438, 2267, \dodoi{10.1093/mnras/stt2342}

\bibitem[{T. {Hayashi} {et~al.}(2011){Hayashi}, {Ishida}, {Terada}, {Bamba}, \&
  {Shionome}}]{Hayashi2011}
{Hayashi}, T., {Ishida}, M., {Terada}, Y., {Bamba}, A., \& {Shionome}, T. 2011,
  \bibinfo{title}{{Suzaku Observation of the Intermediate Polar V1223
  Sagittarii},} \pasj, 63, S739, \dodoi{10.1093/pasj/63.sp3.S739}

\bibitem[{V. {Heard} {\&} R.~S. {Warwick}(2013){Heard} \&
  {Warwick}}]{Heard2013}
{Heard}, V., \& {Warwick}, R.~S. 2013, \bibinfo{title}{{XMM-Newton observations
  of the Galactic Centre Region - I. The distribution of low-luminosity X-ray
  sources},} \mnras, 428, 3462, \dodoi{10.1093/mnras/sts284}

\bibitem[{I. {Heywood} {et~al.}(2022){Heywood}, {Rammala}, {Camilo}, {Cotton},
  {Yusef-Zadeh}, {Abbott}, {Adam}, {Adams}, {Aldera}, {Asad}, \&
  et~al.}]{Heywood2022}
{Heywood}, I., {Rammala}, I., {Camilo}, F., {et~al.} 2022, \bibinfo{title}{{The
  1.28 GHz MeerKAT Galactic Center Mosaic},} \apj, 925, 165,
  \dodoi{10.3847/1538-4357/ac449a}

\bibitem[{J. {Hong} {et~al.}(2016){Hong}, {Mori}, {Hailey}, {Nynka}, {Zhang},
  {Gotthelf}, {Fornasini}, {Krivonos}, {Bauer}, {Perez}, \& et~al.}]{Hong2016}
{Hong}, J., {Mori}, K., {Hailey}, C.~J., {et~al.} 2016, \bibinfo{title}{{NuSTAR
  Hard X-Ray Survey of the Galactic Center Region. II. X-Ray Point Sources},}
  \apj, 825, 132, \dodoi{10.3847/0004-637X/825/2/132}

\bibitem[{J.~S. {Hong} {et~al.}(2009){Hong}, {van den Berg}, {Grindlay}, \&
  {Laycock}}]{Hong2009}
{Hong}, J.~S., {van den Berg}, M., {Grindlay}, J.~E., \& {Laycock}, S. 2009,
  \bibinfo{title}{{Radial Distribution of X-Ray Point Sources Near the Galactic
  Center},} \apj, 706, 223, \dodoi{10.1088/0004-637X/706/1/223}

\bibitem[{G.~H. {Hunter} {et~al.}(2024){Hunter}, {Sormani}, {Beckmann},
  {Vasiliev}, {Glover}, {Klessen}, {Soler}, {Brucy}, {Girichidis},
  {G{\"o}ller}, \& et~al.}]{Hunter2024}
{Hunter}, G.~H., {Sormani}, M.~C., {Beckmann}, J.~P., {et~al.} 2024,
  \bibinfo{title}{{Testing kinematic distances under a realistic Galactic
  potential: Investigating systematic errors in the kinematic distance method
  arising from a non-axisymmetric potential},} \aap, 692, A216,
  \dodoi{10.1051/0004-6361/202450000}

\bibitem[{J.~S. {Kaastra} {\&} J.~A.~M. {Bleeker}(2016){Kaastra} \&
  {Bleeker}}]{Kaastra2016}
{Kaastra}, J.~S., \& {Bleeker}, J.~A.~M. 2016, \bibinfo{title}{{Optimal binning
  of X-ray spectra and response matrix design},} \aap, 587, A151,
  \dodoi{10.1051/0004-6361/201527395}

\bibitem[{T.~R. {Kallman} {et~al.}(2004){Kallman}, {Palmeri}, {Bautista},
  {Mendoza}, \& {Krolik}}]{Kallman2004}
{Kallman}, T.~R., {Palmeri}, P., {Bautista}, M.~A., {Mendoza}, C., \& {Krolik},
  J.~H. 2004, \bibinfo{title}{{Photoionization Modeling and the K Lines of
  Iron},} \apjs, 155, 675, \dodoi{10.1086/424039}

\bibitem[{K. {Koyama} {et~al.}(2007){Koyama}, {Hyodo}, {Inui}, {Nakajima},
  {Matsumoto}, {Tsuru}, {Takahashi}, {Maeda}, {Yamazaki}, {Murakami}, \&
  et~al.}]{Koyama2007}
{Koyama}, K., {Hyodo}, Y., {Inui}, T., {et~al.} 2007, \bibinfo{title}{{Iron and
  Nickel Line Diagnostics for the Galactic Center Diffuse Emission},} \pasj,
  59, S245, \dodoi{10.1093/pasj/59.sp1.S245}

\bibitem[{A. {Kunder} {et~al.}(2012){Kunder}, {Koch}, {Rich}, {de Propris},
  {Howard}, {Stubbs}, {Johnson}, {Shen}, {Wang}, {Robin},
  {et~al.}}]{Kunder2012}
{Kunder}, A., {Koch}, A., {Rich}, R.~M., {et~al.} 2012, \bibinfo{title}{{The
  Bulge Radial Velocity Assay (BRAVA). II. Complete Sample and Data Release},}
  \aj, 143, 57, \dodoi{10.1088/0004-6256/143/3/57}

\bibitem[{K. {Lodders} {et~al.}(2009){Lodders}, {Palme}, \&
  {Gail}}]{Lodders2009}
{Lodders}, K., {Palme}, H., \& {Gail}, H.-P. 2009, \bibinfo{title}{{Abundances
  of the Elements in the Solar System},} Landolt B{\"o}rnstein, 4B, 712,
  \dodoi{10.1007/978-3-540-88055-4_34}

\bibitem[{L. {Luan} {\&} Q.~D. {Wang}(2025){Luan} \& {Wang}}]{Luan2025}
{Luan}, L., \& {Wang}, Q.~D. 2025, \bibinfo{title}{{Diffuse X-Ray Emission in
  M51: A Hierarchical Bayesian Spatially Resolved Spectral Analysis},} \apj,
  986, 167, \dodoi{10.3847/1538-4357/adcf16}

\bibitem[{G.~J.~M. {Luna} {et~al.}(2013){Luna}, {Sokoloski}, {Mukai}, \&
  {Nelson}}]{Luna2013}
{Luna}, G.~J.~M., {Sokoloski}, J.~L., {Mukai}, K., \& {Nelson}, T. 2013,
  \bibinfo{title}{{Symbiotic stars in X-rays},} \aap, 559, A6,
  \dodoi{10.1051/0004-6361/201220792}

\bibitem[{K.~K. {Madsen} {et~al.}(2026){Madsen}, {Grant}, {Burwitz},
  {Earnshaw}, {Forster}, {Guainazzi}, {Kashyap}, {Marshall}, {Markwardt},
  {Meeker-F{\"u}rst}, \& et~al.}]{Madsen2026}
{Madsen}, K.~K., {Grant}, C.~E., {Burwitz}, V., {et~al.} 2026,
  \bibinfo{title}{{International Astrophysical Consortium for High-energy
  Calibration: Summary of the 18th IACHEC Workshop},} arXiv e-prints,
  arXiv:2610.20599, \dodoi{10.48550/arXiv.2610.20599}

\bibitem[{S. {Mandel} {et~al.}(2026){Mandel}, {Mori}, {Ponti}, {Mondal},
  {Hailey}, {Shara}, {Bao}, {Zhang}, {Morris}, {Hong}, \& et~al.}]{Mandel2026}
{Mandel}, S., {Mori}, K., {Ponti}, G., {et~al.} 2026,
  \bibinfo{title}{{Unveiling a Concentration of Hard X-Ray Point Sources in the
  Nuclear Stellar Disk with XMM-Newton},} arXiv e-prints, arXiv:2611.11617,
  \dodoi{10.48550/arXiv.2611.11617}

\bibitem[{P.~J. {McMillan}(2017){McMillan}}]{McMillan2017}
{McMillan}, P.~J. 2017, \bibinfo{title}{{The mass distribution and
  gravitational potential of the Milky Way},} \mnras, 465, 76,
  \dodoi{10.1093/mnras/stw2759}

\bibitem[{K. {Mukai}(2017){Mukai}}]{Mukai2017}
{Mukai}, K. 2017, \bibinfo{title}{{X-Ray Emissions from Accreting White Dwarfs:
  A Review},} \pasp, 129, 062001, \dodoi{10.1088/1538-3873/aa6736}

\bibitem[{K. {Mukai} {et~al.}(2003){Mukai}, {Kinkhabwala}, {Peterson}, {Kahn},
  \& {Paerels}}]{Mukai2003}
{Mukai}, K., {Kinkhabwala}, A., {Peterson}, J.~R., {Kahn}, S.~M., \& {Paerels},
  F. 2003, \bibinfo{title}{{Two Types of X-Ray Spectra in Cataclysmic
  Variables},} \apjl, 586, L77, \dodoi{10.1086/374583}

\bibitem[{M.~P. {Muno} {et~al.}(2004){Muno}, {Baganoff}, {Bautz}, {Feigelson},
  {Garmire}, {Morris}, {Park}, {Ricker}, \& {Townsley}}]{Muno2004}
{Muno}, M.~P., {Baganoff}, F.~K., {Bautz}, M.~W., {et~al.} 2004,
  \bibinfo{title}{{Diffuse X-Ray Emission in a Deep Chandra Image of the
  Galactic Center},} \apj, 613, 326, \dodoi{10.1086/422865}

\bibitem[{M.~P. {Muno} {et~al.}(2009){Muno}, {Bauer}, {Baganoff},
  {Bandyopadhyay}, {Bower}, {Brandt}, {Broos}, {Cotera}, {Eikenberry},
  {Garmire}, \& et~al.}]{Muno2009}
{Muno}, M.~P., {Bauer}, F.~E., {Baganoff}, F.~K., {et~al.} 2009,
  \bibinfo{title}{{A Catalog of X-Ray Point Sources from Two Megaseconds of
  Chandra Observations of the Galactic Center},} \apjs, 181, 110,
  \dodoi{10.1088/0067-0049/181/1/110}

\bibitem[{S. {Nakashima} {et~al.}(2013){Nakashima}, {Nobukawa}, {Uchida},
  {Tanaka}, {Tsuru}, {Koyama}, {Murakami}, \& {Uchiyama}}]{Nakashima2013}
{Nakashima}, S., {Nobukawa}, M., {Uchida}, H., {et~al.} 2013,
  \bibinfo{title}{{Discovery of the Recombining Plasma in the South of the
  Galactic Center: A Relic of the Past Galactic Center Activity?},} \apj, 773,
  20, \dodoi{10.1088/0004-637X/773/1/20}

\bibitem[{M. {Nauenberg}(1972){Nauenberg}}]{Nauenberg1972}
{Nauenberg}, M. 1972, \bibinfo{title}{{Analytic Approximations to the
  Mass-Radius Relation and Energy of Zero-Temperature Stars},} \apj, 175, 417,
  \dodoi{10.1086/151568}

\bibitem[{V. {Nezabudkin} {et~al.}(2026){Nezabudkin}, {Krivonos}, {Sazonov},
  {Burenin}, {Lutovinov}, {Filippova}, {Tkachenko}, \&
  {Pavlinsky}}]{Nezabudkin2026}
{Nezabudkin}, V., {Krivonos}, R., {Sazonov}, S., {et~al.} 2026,
  \bibinfo{title}{{X-ray emission of the Nuclear Stellar Disk as seen by
  SRG/ART-XC},} Journal of High Energy Astrophysics, 50, 100473,
  \dodoi{10.1016/j.jheap.2025.100473}

\bibitem[{S. {Nishiyama} {et~al.}(2013){Nishiyama}, {Yasui}, {Nagata},
  {Yoshikawa}, {Uchiyama}, {Sch{\"o}del}, {Hatano}, {Sato}, {Sugitani},
  {Suenaga}, \& et~al.}]{Nishiyama2013}
{Nishiyama}, S., {Yasui}, K., {Nagata}, T., {et~al.} 2013,
  \bibinfo{title}{{Magnetically Confined Interstellar Hot Plasma in the Nuclear
  Bulge of Our Galaxy},} \apjl, 769, L28, \dodoi{10.1088/2041-8205/769/2/L28}

\bibitem[{F. {Nogueras-Lara} {et~al.}(2020){Nogueras-Lara}, {Sch{\"o}del},
  {Gallego-Calvente}, {Gallego-Cano}, {Shahzamanian}, {Dong}, {Neumayer},
  {Hilker}, {Najarro}, {Nishiyama}, \& et~al.}]{Nogueras-Lara2020}
{Nogueras-Lara}, F., {Sch{\"o}del}, R., {Gallego-Calvente}, A.~T., {et~al.}
  2020, \bibinfo{title}{{Early formation and recent starburst activity in the
  nuclear disk of the Milky Way},} Nature Astronomy, 4, 377,
  \dodoi{10.1038/s41550-019-0967-9}

\bibitem[{Y. {Ohshiro} {et~al.}(2026){Ohshiro}, {Terada}, {Ichikawa},
  {Motogami}, {Ishida}, {Mukai}, {Nobukawa}, {Hayashi}, {Kimura}, \&
  {Takeo}}]{Ohshiro2026}
{Ohshiro}, Y., {Terada}, Y., {Ichikawa}, T., {et~al.} 2026,
  \bibinfo{title}{{Tracing the Orbital Motion of the Accreting White Dwarf in
  EX~Hydrae with XRISM/Resolve},} arXiv e-prints, arXiv:2606.28915

\bibitem[{A. {Ono} {et~al.}(2019){Ono}, {Uchiyama}, {Yamauchi}, {Nobukawa},
  {Nobukawa}, \& {Koyama}}]{Ono2019}
{Ono}, A., {Uchiyama}, H., {Yamauchi}, S., {et~al.} 2019,
  \bibinfo{title}{{X-ray spectra of Sagittarius A East and diffuse X-ray
  background near the Galactic center},} \pasj, 71, 52,
  \dodoi{10.1093/pasj/psz025}

\bibitem[{A.~F. {Pala} {et~al.}(2022){Pala}, {G{\"a}nsicke}, {Belloni},
  {Parsons}, {Marsh}, {Schreiber}, {Breedt}, {Knigge}, {Sion}, {Szkody}, \&
  et~al.}]{Pala2022}
{Pala}, A.~F., {G{\"a}nsicke}, B.~T., {Belloni}, D., {et~al.} 2022,
  \bibinfo{title}{{Constraining the evolution of cataclysmic variables via the
  masses and accretion rates of their underlying white dwarfs},} \mnras, 510,
  6110, \dodoi{10.1093/mnras/stab3449}

\bibitem[{M. {Parra} {et~al.}(2026){Parra} {et~al.}}]{Parra2026}
{Parra}, M., {et~al.} 2026, \bibinfo{title}{{XRISM spectroscopy of a crowded
  Galactic center region -- I. Disentangling the sources in the field of
  view},} arXiv e-prints, arXiv:2603.27236.
\newblock \doarXiv{2603.27236}

\bibitem[{K. {Perez} {et~al.}(2015){Perez}, {Hailey}, {Bauer}, {Krivonos},
  {Mori}, {Baganoff}, {Barri{\`e}re}, {Boggs}, {Christensen}, {Craig}, \&
  et~al.}]{Perez2015}
{Perez}, K., {Hailey}, C.~J., {Bauer}, F.~E., {et~al.} 2015,
  \bibinfo{title}{{Extended hard-X-ray emission in the inner few parsecs of the
  Galaxy},} \nat, 520, 646, \dodoi{10.1038/nature14353}

\bibitem[{G. {Ponti} {et~al.}(2015){Ponti}, {Morris}, {Terrier}, {Haberl},
  {Sturm}, {Clavel}, {Soldi}, {Goldwurm}, {Predehl}, {Nandra}, \&
  et~al.}]{Ponti2015}
{Ponti}, G., {Morris}, M.~R., {Terrier}, R., {et~al.} 2015,
  \bibinfo{title}{{The XMM-Newton view of the central degrees of the Milky
  Way},} \mnras, 453, 172, \dodoi{10.1093/mnras/stv1331}

\bibitem[{G. {Ponti} {et~al.}(2019){Ponti}, {Hofmann}, {Churazov}, {Morris},
  {Haberl}, {Nandra}, {Terrier}, {Clavel}, \& {Goldwurm}}]{Ponti2019}
{Ponti}, G., {Hofmann}, F., {Churazov}, E., {et~al.} 2019, \bibinfo{title}{{An
  X-ray chimney extending hundreds of parsecs above and below the Galactic
  Centre},} \nat, 567, 347, \dodoi{10.1038/s41586-019-1009-6}

\bibitem[{M. {Revnivtsev} {et~al.}(2009){Revnivtsev}, {Sazonov}, {Churazov},
  {Forman}, {Vikhlinin}, \& {Sunyaev}}]{Revnivtsev2009}
{Revnivtsev}, M., {Sazonov}, S., {Churazov}, E., {et~al.} 2009,
  \bibinfo{title}{{Discrete sources as the origin of the Galactic X-ray ridge
  emission},} \nat, 458, 1142, \dodoi{10.1038/nature07946}

\bibitem[{M. {Revnivtsev} {et~al.}(2006){Revnivtsev}, {Sazonov}, {Gilfanov},
  {Churazov}, \& {Sunyaev}}]{Revnivtsev2006}
{Revnivtsev}, M., {Sazonov}, S., {Gilfanov}, M., {Churazov}, E., \& {Sunyaev},
  R. 2006, \bibinfo{title}{{Origin of the Galactic ridge X-ray emission},}
  \aap, 452, 169, \dodoi{10.1051/0004-6361:20054268}

\bibitem[{M. {Revnivtsev} {et~al.}(2007){Revnivtsev}, {Vikhlinin}, \&
  {Sazonov}}]{Revnivtsev2007}
{Revnivtsev}, M., {Vikhlinin}, A., \& {Sazonov}, S. 2007,
  \bibinfo{title}{{Resolving the Galactic ridge X-ray background},} \aap, 473,
  857, \dodoi{10.1051/0004-6361:20066850}

\bibitem[{S. {Sazonov} {et~al.}(2006){Sazonov}, {Revnivtsev}, {Gilfanov},
  {Churazov}, \& {Sunyaev}}]{Sazonov2006}
{Sazonov}, S., {Revnivtsev}, M., {Gilfanov}, M., {Churazov}, E., \& {Sunyaev},
  R. 2006, \bibinfo{title}{{X-ray luminosity function of faint point sources in
  the Milky Way},} \aap, 450, 117, \dodoi{10.1051/0004-6361:20054297}

\bibitem[{M. {Schultheis} {et~al.}(2021){Schultheis}, {Fritz}, {Nandakumar},
  {Rojas-Arriagada}, {Nogueras-Lara}, {Feldmeier-Krause}, {Gerhard},
  {Neumayer}, {Patrick}, {Prieto}, \& et~al.}]{Schultheis2021}
{Schultheis}, M., {Fritz}, T.~K., {Nandakumar}, G., {et~al.} 2021,
  \bibinfo{title}{{The nuclear stellar disc of the Milky Way: A dynamically
  cool and metal-rich component possibly formed from the central molecular
  zone},} \aap, 650, A191, \dodoi{10.1051/0004-6361/202140499}

\bibitem[{A.~W. {Shaw} {et~al.}(2020){Shaw}, {Heinke}, {Mukai}, {Tomsick},
  {Doroshenko}, {Suleimanov}, {Buisson}, {Gandhi}, {Grefenstette}, {Hare}, \&
  et~al.}]{Shaw2020}
{Shaw}, A.~W., {Heinke}, C.~O., {Mukai}, K., {et~al.} 2020,
  \bibinfo{title}{{Measuring the masses of magnetic white dwarfs: a NuSTAR
  legacy survey},} \mnras, 498, 3457, \dodoi{10.1093/mnras/staa2592}

\bibitem[{R.~K. {Smith} {et~al.}(2001){Smith}, {Brickhouse}, {Liedahl}, \&
  {Raymond}}]{Smith2001}
{Smith}, R.~K., {Brickhouse}, N.~S., {Liedahl}, D.~A., \& {Raymond}, J.~C.
  2001, \bibinfo{title}{{Collisional Plasma Models with APEC/APED:
  Emission-Line Diagnostics of Hydrogen-like and Helium-like Ions},} \apjl,
  556, L91, \dodoi{10.1086/322992}

\bibitem[{M.~C. {Sormani} {et~al.}(2022{\natexlab{a}}){Sormani}, {Gerhard},
  {Portail}, {Vasiliev}, \& {Clarke}}]{Sormani2022b}
{Sormani}, M.~C., {Gerhard}, O., {Portail}, M., {Vasiliev}, E., \& {Clarke}, J.
  2022{\natexlab{a}}, \bibinfo{title}{{The stellar mass distribution of the
  Milky Way's bar: an analytical model},} \mnras, 514, L1,
  \dodoi{10.1093/mnrasl/slac046}

\bibitem[{M.~C. {Sormani} {et~al.}(2020){Sormani}, {Magorrian},
  {Nogueras-Lara}, {Neumayer}, {Sch{\"o}nrich}, {Klessen}, \&
  {Mastrobuono-Battisti}}]{Sormani2020}
{Sormani}, M.~C., {Magorrian}, J., {Nogueras-Lara}, F., {et~al.} 2020,
  \bibinfo{title}{{Jeans modelling of the Milky Way's nuclear stellar disc},}
  \mnras, 499, 7, \dodoi{10.1093/mnras/staa2785}

\bibitem[{M.~C. {Sormani} {et~al.}(2022{\natexlab{b}}){Sormani}, {Sanders},
  {Fritz}, {Smith}, {Gerhard}, {Sch{\"o}del}, {Magorrian}, {Neumayer},
  {Nogueras-Lara}, {Feldmeier-Krause}, \& et~al.}]{Sormani2022}
{Sormani}, M.~C., {Sanders}, J.~L., {Fritz}, T.~K., {et~al.}
  2022{\natexlab{b}}, \bibinfo{title}{{Self-consistent modelling of the Milky
  Way's nuclear stellar disc},} \mnras, 512, 1857,
  \dodoi{10.1093/mnras/stac639}

\bibitem[{M. {Tashiro} {et~al.}(2025){Tashiro}, {Kelley}, {Watanabe},
  {Maejima}, {Reichenthal}, {Toda}, {Hartz}, {Santovincenzo}, {Matsushita},
  {Yamaguchi}, \& et~al.}]{Tashiro2025}
{Tashiro}, M., {Kelley}, R., {Watanabe}, S., {et~al.} 2025,
  \bibinfo{title}{{X-Ray Imaging and Spectroscopy Mission},} \pasj, 77, S1,
  \dodoi{10.1093/pasj/psaf023}

\bibitem[{Y. {Terada} {et~al.}(2004){Terada}, {Ishida}, \&
  {Makishima}}]{Terada2004}
{Terada}, Y., {Ishida}, M., \& {Makishima}, K. 2004, \bibinfo{title}{{The
  Anisotropic Transfer of Resonance Photons in Hot Plasmas on Magnetized White
  Dwarfs},} \pasj, 56, 533, \dodoi{10.1093/pasj/56.3.533}

\bibitem[{Y. {Terada} {et~al.}(2026){Terada}, {Mori}, {Hayashi}, {Bridges},
  {Ishida}, {Schwope}, {Kimura}, {Nobukawa}, {Buckley}, {Balman}, \&
  et~al.}]{Terada2026}
{Terada}, Y., {Mori}, K., {Hayashi}, T., {et~al.} 2026, \bibinfo{title}{{Plasma
  Dynamics of Radiative Cooling Accretion Flow in AM Herculis with XRISM},}
  \apj, 1002, 196, \dodoi{10.3847/1538-4357/ae5f97}

\bibitem[{H. {Uchiyama} {et~al.}(2011){Uchiyama}, {Nobukawa}, {Tsuru},
  {Koyama}, \& {Matsumoto}}]{Uchiyama2011}
{Uchiyama}, H., {Nobukawa}, M., {Tsuru}, T.~G., {Koyama}, K., \& {Matsumoto},
  H. 2011, \bibinfo{title}{{Global Distribution of Fe K{\ensuremath{\alpha}}
  Lines in the Galactic Center Region Observed with the Suzaku Satellite},}
  \pasj, 63, S903, \dodoi{10.1093/pasj/63.sp3.S903}

\bibitem[{E. {Vasiliev}(2019){Vasiliev}}]{Vasiliev2019}
{Vasiliev}, E. 2019, \bibinfo{title}{{AGAMA: action-based galaxy modelling
  architecture},} \mnras, 482, 1525, \dodoi{10.1093/mnras/sty2672}

\bibitem[{D.~A. {Verner} {et~al.}(1996){Verner}, {Ferland}, {Korista}, \&
  {Yakovlev}}]{Verner1996}
{Verner}, D.~A., {Ferland}, G.~J., {Korista}, K.~T., \& {Yakovlev}, D.~G. 1996,
  \bibinfo{title}{{Atomic Data for Astrophysics. II. New Analytic Fits for
  Photoionization Cross Sections of Atoms and Ions},} \apj, 465, 487,
  \dodoi{10.1086/177435}

\bibitem[{Q.~D. {Wang}(2022){Wang}}]{Wang2022}
{Wang}, Q.~D. 2022, \bibinfo{title}{{X-ray Insight into High-Energy Processes
  in Extreme Galactic Nuclear Environment},} Universe, 8, 515,
  \dodoi{10.3390/universe8100515}

\bibitem[{Q.~D. {Wang} {et~al.}(2002){Wang}, {Gotthelf}, \& {Lang}}]{Wang2002}
{Wang}, Q.~D., {Gotthelf}, E.~V., \& {Lang}, C.~C. 2002, \bibinfo{title}{{A
  faint discrete source origin for the highly ionized iron emission from the
  Galactic Centre region},} \nat, 415, 148, \dodoi{10.1038/415148a}

\bibitem[{J. {Wilms} {et~al.}(2000){Wilms}, {Allen}, \& {McCray}}]{Wilms2000}
{Wilms}, J., {Allen}, A., \& {McCray}, R. 2000, \bibinfo{title}{{On the
  Absorption of X-Rays in the Interstellar Medium},} \apj, 542, 914,
  \dodoi{10.1086/317016}

\bibitem[{{}{XRISM Collaboration} {et~al.}(2025{\natexlab{a}}){XRISM
  Collaboration}, {Audard}, {Awaki}, {Ballhausen}, {Bamba}, {Behar},
  {et~al.}}]{XrismCollaboration2025b}
{XRISM Collaboration}, {Audard}, M., {Awaki}, H., {et~al.} 2025{\natexlab{a}},
  \bibinfo{title}{{Overionized plasma in the supernova remnant Sagittarius A
  East anchored by XRISM observations},} \pasj, 77, L1,
  \dodoi{10.1093/pasj/psae111}

\bibitem[{{}{XRISM Collaboration} {et~al.}(2025{\natexlab{b}}){XRISM
  Collaboration}, {Audard}, {Awaki}, {Ballhausen}, {Bamba}, {Behar},
  {Boissay-Malaquin}, {Brenneman}, {Brown}, {Corrales}, \&
  et~al.}]{XrismCollaboration2025}
{XRISM Collaboration}, {Audard}, M., {Awaki}, H., {et~al.} 2025{\natexlab{b}},
  \bibinfo{title}{{Delving into the depths of NGC 3783 with XRISM: II.
  Cross-calibration of X-ray instruments used in the large, multi-mission
  observational campaign},} \aap, 702, A147,
  \dodoi{10.1051/0004-6361/202556000}

\bibitem[{X.-j. {Xu} {et~al.}(2019){Xu}, {Li}, {Zhu}, {Cheng}, {Li}, \&
  {Yu}}]{Xu2019}
{Xu}, X.-j., {Li}, Z., {Zhu}, Z., {et~al.} 2019, \bibinfo{title}{{Massive White
  Dwarfs in the Galactic Center: A Chandra X-Ray Spectroscopy of Cataclysmic
  Variables},} \apj, 882, 164, \dodoi{10.3847/1538-4357/ab32df}

\bibitem[{X.-j. {Xu} {et~al.}(2016){Xu}, {Wang}, \& {Li}}]{Xu2016}
{Xu}, X.-j., {Wang}, Q.~D., \& {Li}, X.-D. 2016, \bibinfo{title}{{Fe Line
  Diagnostics of Cataclysmic Variables and Galactic Ridge X-Ray Emission},}
  \apj, 818, 136, \dodoi{10.3847/0004-637X/818/2/136}

\bibitem[{K. {Yasui} {et~al.}(2015){Yasui}, {Nishiyama}, {Yoshikawa},
  {Nagatomo}, {Uchiyama}, {Tsuru}, {Koyama}, {Tamura}, {Kwon}, {Sugitani}, \&
  et~al.}]{Yasui2015}
{Yasui}, K., {Nishiyama}, S., {Yoshikawa}, T., {et~al.} 2015,
  \bibinfo{title}{{Number density distribution of near-infrared sources on a
  sub-degree scale in the Galactic center: Comparison with the Fe XXV
  K{\ensuremath{\alpha}} line at 6.7 keV},} \pasj, 67, 123,
  \dodoi{10.1093/pasj/psv100}

\bibitem[{T. {Yuasa} {et~al.}(2012){Yuasa}, {Makishima}, \&
  {Nakazawa}}]{Yuasa2012}
{Yuasa}, T., {Makishima}, K., \& {Nakazawa}, K. 2012,
  \bibinfo{title}{{Broadband Spectral Analysis of the Galactic Ridge X-Ray
  Emission},} \apj, 753, 129, \dodoi{10.1088/0004-637X/753/2/129}

\bibitem[{S. {Zhang} {et~al.}(2019){Zhang}, {Wang}, {Foster}, {Sun}, {Li}, \&
  {Ji}}]{Zhang2019}
{Zhang}, S., {Wang}, Q.~D., {Foster}, A.~R., {et~al.} 2019,
  \bibinfo{title}{{XMM-Newton RGS Spectroscopy of the M31 Bulge. I. Evidence
  for a Past AGN Half a Million Years Ago},} \apj, 885, 157,
  \dodoi{10.3847/1538-4357/ab4a0f}

\bibitem[{Z. {Zhu} {et~al.}(2018){Zhu}, {Li}, \& {Morris}}]{Zhu2018}
{Zhu}, Z., {Li}, Z., \& {Morris}, M.~R. 2018, \bibinfo{title}{{An Ultradeep
  Chandra Catalog of X-Ray Point Sources in the Galactic Center Star Cluster},}
  \apjs, 235, 26, \dodoi{10.3847/1538-4365/aab14f}

\bibitem[{M. {Zorotovic} {et~al.}(2011){Zorotovic}, {Schreiber}, \&
  {G{\"a}nsicke}}]{Zorotovic2011}
{Zorotovic}, M., {Schreiber}, M.~R., \& {G{\"a}nsicke}, B.~T. 2011,
  \bibinfo{title}{{Post common envelope binaries from SDSS. XI. The white dwarf
  mass distributions of CVs and pre-CVs},} \aap, 536, A42,
  \dodoi{10.1051/0004-6361/201116626}

\end{thebibliography}
\bibliographystyle{aasjournalv7.1}

\end{document}